\ifdefined\XeTeXversion
  \makeatletter\@namedef{ver@breakurl.sty}{2026/10/28 XeTeX compatibility}\makeatother
\fi
\PassOptionsToPackage{sort}{natbib}
\documentclass[paper]{JFM-FLM_Au}
\usepackage{booktabs,array,multirow,tabularx}
\usepackage{amsmath,amssymb}
\usepackage{graphicx}
\usepackage{placeins}
\usepackage{siunitx}
\usepackage{makecell}
\usepackage{threeparttable}
\usepackage[T1]{fontenc}
\lefttitle{Drag-distribution roughness model}
\righttitle{Drag-distribution roughness model}

\author{Kang Liu\aff{1}, Alexander Stroh\aff{2}, Yongcan Chen\aff{1},
  Feng Jin\aff{1} \and Zhaowei Liu\aff{1}}
\affiliation{\aff{1}State Key Laboratory of Hydroscience and Engineering, Tsinghua University, Beijing, 100084, China
  \aff{2}Institute of Fluid Mechanics, Karlsruhe Institute of Technology, Karlsruhe, 76131, Germany}

\makeatletter
\def\@corresau{\textbf{Corresponding authors:}~%
  \begin{tabular}[t]{@{}l@{}}
    Alexander Stroh, \href{mailto:alexander.stroh@kit.edu}{alexander.stroh@kit.edu}\\
    Zhaowei Liu, \href{mailto:liuzhw@tsinghua.edu.cn}{liuzhw@tsinghua.edu.cn}
  \end{tabular}}
\hypersetup{hidelinks}
\title{A drag-distribution roughness model for predicting equivalent sand-grain roughness across diverse surface morphologies}
\begin{document}
\raggedbottom
\maketitle
\begin{abstract}
Predicting the equivalent sand-grain roughness $k_s$ of diverse surface morphologies remains challenging. Existing physics-based models resolve local pressure drag but prescribe the associated vertical length scale geometrically, potentially limiting accuracy and transferability. The proposed drag-distribution roughness model (DRM) derives the reference velocity and height of the fully rough logarithmic law from a single pressure-drag field, modelled from the three-dimensional topography with local surface orientation, height-autocorrelation scale and continuous upstream sheltering. The integrated drag magnitude sets the reference velocity, and the wall-normal drag distribution sets the reference height as the distance between the drag centroid and the 95\% cumulative-drag height. Across 260 cases in seven morphology classes, the DRM achieves a class-balanced mean relative error of 29.1\% under leave-one-class-out cross-validation, compared with 43.1--67.2\% for four existing models under the same protocol. A controlled ablation shows that refining the pressure-drag representation consistently improves predictions with the drag-based reference height, but not systematically with geometric heights. Compared with direct numerical simulation of a grit-blasted surface, the DRM misses local drag features but closely reproduces the wall-normal drag distribution that sets the reference height. Modelled drag centroids for four morphologies follow independently reported values with an accuracy comparable to the wind-shade model. The DRM also captures the non-monotonic response to element density, albeit weaker than observed, and the larger roughness of peak-dominated than pit-dominated surfaces, both explained by the modelled drag magnitude and distribution. Pressure-drag magnitude and wall-normal distribution thus jointly link surface morphology to $k_s$, providing a physical basis for transferable roughness prediction.
\end{abstract}

\FloatBarrier
\section{Introduction}

Surface roughness strongly influences wall drag, heat transfer and mass transfer in wall-bounded turbulence, with important consequences for hydraulic engineering \citep{Aberle2022Directional}, maritime transport \citep{Z8N4XRX3W} and aeronautical applications \citep{ZSDM92NPQ}. Its effect on wall drag is commonly characterised by the equivalent sand-grain roughness $k_{s}$, defined as the size of Nikuradse's sand grains producing the same drag in the fully rough regime. For high-Reynolds-number flows that reach this regime, $k_{s}$ provides a Reynolds-number-independent measure of the hydraulic effectiveness of a given surface \citep{Z8N4XRX3W,ZTGK8K2FF,Z9LDZDV4C}. Predicting $k_{s}$ directly from three-dimensional surface topography is therefore important and remains challenging because roughness-induced drag depends not only on surface amplitude but also on shape, orientation, spatial arrangement and mutual sheltering \citep{ZQ9IYEEDY}. Surfaces with similar conventional geometric statistics can exhibit markedly different hydraulic responses \citep{ZZPCZZWWI,ZKICCXX68}, highlighting the need for accurate and transferable roughness prediction models.

Existing approaches to roughness prediction include empirical correlations, data-driven models and physics-based analytical formulations. Empirical correlations \citep{Z7HEXBP9M,ZVA3ZX2ZA,ZZPCZZWWI,Ma2023,Abdelaziz2024} typically relate $k_{s}$ to a small set of geometric descriptors (e.g. root-mean-square height, skewness and effective slope), whereas data-driven models learn nonlinear relationships between $k_{s}$ and more extensive statistical and spectral descriptors of surface morphology \citep{Z79MKL5MJ,ZC75R3IR4,ZZLZXKXR5,ZFJJGC35M}, which can be further reduced to correlations based on geometric descriptors through e.g. symbolic regression~\citep{Dalpke2026}. Physics-based analytical models \citep{ZY9XIXJN2,ZCWG9IM7P,ZAMU97F24} explicitly represent the momentum-transfer mechanisms underlying roughness-induced drag, providing an interpretable basis for prediction and physical guidance for further model development. In the fully rough regime, pressure drag generally dominates the surface resistance \citep{Z8N4XRX3W}. Accordingly, an important class of analytical models estimates pressure drag from surface geometry and relates it to $k_{s}$ through the fully rough logarithmic law \citep{ZTGK8K2FF,ZCWG9IM7P}:

\begin{equation}
U_R^ +  = \frac{1}{\kappa }\ln \left( {\frac{{{L_R}}}{{{k_s}}}} \right) + {B_s},
\label{eq:fully-rough-log-law}
\end{equation}
where $U_R^ +  = {U_R}/{u_\tau }$ is the dimensionless reference velocity, ${u_\tau }$ is the friction velocity, $\kappa{}$ is the von Kármán constant, $B_{s}$ is the fully rough intercept and $L_{R}$ is the corresponding reference height. For predictive models based solely on surface geometry, where the mean velocity profile is unknown a priori, the reference velocity is typically inferred from a simplified drag balance, whereas the reference height requires a separate geometric or physical closure \citep{ZCWG9IM7P}. These two quantities influence $k_{s}$ differently: the reference velocity reflects the estimated drag magnitude and enters the prediction exponentially, while the reference height sets the multiplicative length scale. Their physically consistent determination is therefore central to analytical roughness prediction.

Considerable progress has been made in modelling the pressure-drag response used to determine the reference velocity. \citet{ZAMU97F24} developed an analytical framework for drag partition and mutual sheltering, while \citet{ZY9XIXJN2} incorporated obstacle drag coefficients and surface density into aerodynamic roughness prediction. \citet{ZHPU6LFE5} further developed drag-partition theory across roughness densities. Subsequent models accounted for roughness-element configuration, canopy velocity attenuation and sheltering between roughness scales \citep{Z6ABN5N9Q,ZVSH2T7VM}. More recently, \citet{ZCWG9IM7P} proposed the wind-shade model, which estimates spatially resolved pressure drag directly from surface topography by accounting for local inclination, flow orientation and upstream sheltering. Parallel investigations have shown that the drag contribution of surface features depends on their horizontal length scale and spatial organisation, not only on one-point height statistics. Numerical investigations of Fourier-filtered roughness revealed differences in the drag relevance of different wavelength ranges \citep{ZBGFUJUC8}, while data-driven analyses identified drag-relevant roughness scales \citep{ZZLZXKXR5}. \citet{ZKICCXX68} further demonstrated that two-point height correlations can distinguish surfaces with similar one-point statistics but different roughness arrangements. Together, these advances have progressively enriched the geometric and physical information available for modelling local pressure drag and the associated reference velocity.

By comparison, reference-height closures remain largely tied to prescribed geometric scales or separate parameterisations. \citet{ZY9XIXJN2}, for example, parameterised the zero-plane displacement using plan-area density, whereas the wind-shade model defines its reference height using a high-order moment of positive surface elevations \citep{ZCWG9IM7P}. A physical connection between drag distribution and reference height follows from \citet{ZZJ3JI7VQ}, who interpreted the zero-plane displacement $d$ as the centroid of the surface drag distribution. This interpretation motivates the widespread use of displacement-adjusted roughness heights, such as $h-d$ ($h$ is the roughness-element or canopy height), in roughness and canopy-flow models \citep{ZNXL5WQ3B,ZAMU97F24,ZKMDIYNPZ,Z6ABN5N9Q,ZVSH2T7VM}. Although such formulations account for the effective elevation of drag action, their upper reference elevation remains geometrically prescribed. While this choice is natural for uniform-height roughness arrays, it may be sensitive to isolated peaks on irregular surfaces, whose contribution to pressure drag depends on local geometry and sheltering, potentially compromising predictive accuracy for diverse surface morphologies.

This limitation creates a structural imbalance in physics-based analytical roughness modelling: increasingly detailed representations of local pressure drag refine the reference velocity, while the corresponding reference heights remain largely governed by geometric measures. The underlying problem is that such geometric measures do not necessarily reflect surface drag characteristics. For example, isolated high peaks may contribute relatively little pressure drag, while changes in roughness density and associated sheltering can redistribute the drag vertically and alter $k_{s}$ even at fixed nominal element height \citep{ZCPVF5XSN}. Consequently, the reference height should reflect the wall-normal distribution of pressure drag, which geometric height measures may not adequately capture, limiting the benefits of progressively refined local pressure-drag modelling. This motivates a reference-height formulation informed by the wall-normal drag distribution and a closer examination of its coupling with the reference-velocity closure.

The present study addresses this imbalance by developing a drag-distribution roughness model (DRM) that determines the reference velocity and reference height from a common pressure-drag field constructed from three-dimensional surface topography. The model incorporates local surface orientation, height-autocorrelation-scale morphology and continuous upstream sheltering to represent the spatially varying pressure drag. The integrated drag magnitude determines the reference velocity, while its wall-normal distribution defines the reference height through the separation between the drag centroid and a cumulative-drag quantile height. These two complementary quantities are then combined through the fully rough logarithmic law to predict $k_{s}$ using only two globally calibrated coefficients, with all structural parameters fixed a priori.

The DRM is evaluated against a literature-assembled database of 260 cases spanning seven roughness morphology classes in the fully rough regime. Predictive performance and cross-morphology transferability are assessed through leave-one-class-out cross-validation and comparisons with four existing representative models, while ablation analysis and independent physical validation examine the contributions and mechanistic consistency of the proposed formulation. The remainder of the paper is organised as follows: \S\ref{sec:method} presents the DRM formulation, while \S\ref{sec:results} evaluates its predictive performance and the contributions of individual model components. \S\ref{sec:discussion} discusses the physical consistency and broader implications of the model, followed by the main conclusions in \S\ref{sec:conclusions}.

\FloatBarrier
\section{Method}\label{sec:method}

\subsection{Problem definition and fully rough prediction framework}

Consider fully rough turbulent flow over a rough surface represented by a single-valued height field $z = h(x, y)$, where $x, y$ and $z$ denote the streamwise, spanwise and wall-normal directions, respectively. The mean-subtracted surface elevation and root-mean-square height are defined as

\begin{equation}
\tilde h\left( {x,y} \right) = h(x,y) - {\left\langle h \right\rangle _A} \quad \text{and} \quad {k_{{\text{rms}}}} = \left\langle {{{\tilde h}^2}} \right\rangle _A^{1/2},
\label{eq:2.1}
\end{equation}
where ${\left\langle  \cdot  \right\rangle _A}$ denotes averaging over the planform area $A$. This surface representation provides the geometric input for physics-based roughness prediction.

Physics-based analytical prediction of $k_{s}$ under fully rough conditions generally involves three interconnected components: (i) a local pressure-response closure that relates surface geometry to the spatially varying pressure field; (ii) a streamwise force balance that integrates the streamwise pressure forces to the total wall stress, thereby determining a reference velocity; and (iii) a reference-height closure that specifies the characteristic vertical scale associated with roughness-induced drag. The resulting reference velocity $U_R$ and height $L_R$ are combined through the fully rough logarithmic law \citep{ZTGK8K2FF,ZCWG9IM7P}:

\begin{equation}
\frac{{{k_s}}}{{{k_{{\text{rms}}}}}} = \frac{{{L_R}}}{{{k_{{\text{rms}}}}}}\exp \left( {\kappa \left( {{B_s} - U_R^ + } \right)} \right).
\label{eq:2.2}
\end{equation}

The wind-shade model provides an example of this framework~\citep{ZCWG9IM7P}. It estimates the local pressure response through a piecewise potential-flow approximation and accounts for upstream sheltering by a binary exposure criterion based on backward-horizon geometry. The integrated streamwise pressure force determines the reference velocity, whereas the reference height is independently prescribed from a high-order moment of positive surface elevations ${L_R} = {a_L}{k_p} = {a_L}{\left\langle {{{\left[ {\max \left( {\tilde h,0} \right)} \right]}^p}} \right\rangle ^{1/p}}$, where $p = 8$ and $a_{L}$ is a fitted coefficient. 
However, it treats upstream sheltering as binary, its local pressure response depends only on the pointwise surface orientation without accounting for the horizontal length scale of the surrounding morphology, and its reference height is prescribed from surface-elevation statistics rather than derived from the drag distribution.

\begin{figure}[htbp]
\centering
\includegraphics[width=\linewidth,height=0.70\textheight,keepaspectratio]{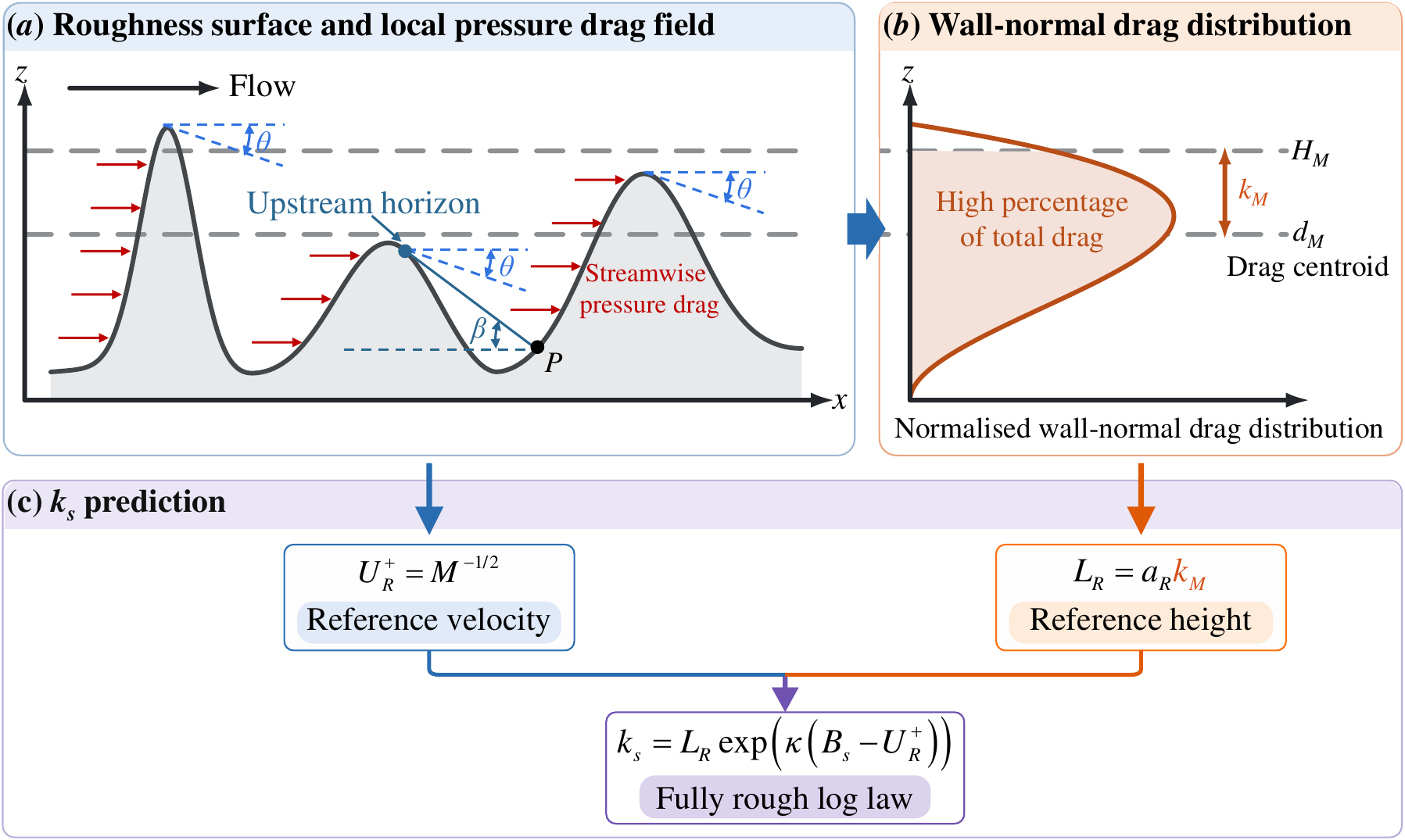}
\caption{Schematic of the drag-distribution roughness model (DRM). $(a)$ Streamwise roughness profile illustrating upstream sheltering at a surface point $P$, with the backward-horizon angle $\beta$ characterising upstream obstruction relative to the turbulence-spreading angle $\theta$. $(b)$ Normalised wall-normal pressure-drag distribution. The shaded area contains a prescribed fraction $\eta$ (95\%) of the total modelled pressure drag, defining the corresponding cumulative-drag height $H_M$. The distance from the drag centroid $d_M$ to $H_M$ defines the drag-distribution scale $k_M$. $(c)$ Prediction framework linking the local pressure-drag field to the equivalent sand-grain roughness $k_s$ through two complementary pathways: the integrated drag magnitude $M$ determines the reference velocity $U_R^+$, while the wall-normal drag distribution determines the reference height $L_R$ through $k_M$ with an adjustable global coefficient $a_{R}$.}\label{fig:1}
\end{figure}

Building on this framework, the DRM introduces three refinements: (i) a continuous sheltering function to capture the gradual attenuation of the local pressure response with increasing upstream blockage; (ii) a momentum-change-based local pressure-response closure incorporating a height-autocorrelation-scale correction to account for the horizontal length scale of the surrounding morphology; and (iii) a reference height derived from the wall-normal distribution of the modelled pressure drag to characterise the effective vertical extent of drag action. Together, these refinements enable the reference velocity and height to be determined from a common pressure-drag field. Table~\ref{tab:1} summarises the principal differences between the wind-shade model and the DRM; figure~\ref{fig:1} illustrates the overall DRM framework, and Appendix~\ref{app:drm-discretisation} details its numerical implementation on gridded surfaces.

\begin{table}
\centering
\small\renewcommand{\arraystretch}{1.15}
\begin{tabularx}{\linewidth}{@{}>{\raggedright\arraybackslash}p{0.22\linewidth}>{\raggedright\arraybackslash}X>{\raggedright\arraybackslash}X@{}}
\toprule
\textbf{Model component} & \textbf{Wind-shade model} & \textbf{DRM} \\
 & {\footnotesize \citep{ZCWG9IM7P}} & {\footnotesize (present study)} \\[4pt]
\midrule
Local pressure response
  & Piecewise potential-flow approximation over inclined surface facets
  & Momentum-change-based closure with a height-autocorrelation-scale correction \\ \addlinespace[3pt]
Upstream sheltering
  & Binary
  & Continuous \\ \addlinespace[3pt]
Reference height
  & High-order moment of positive surface elevations
  & Vertical scale based on the wall-normal distribution of drag \\
\bottomrule
\end{tabularx}
\caption{Comparison of the principal modelling differences between the wind-shade model and the proposed drag-distribution roughness model (DRM).}
\label{tab:1}
\end{table}

\subsection{Modelling the local pressure-drag field}\label{sec:local-drag}

Based on the streamwise force balance (Appendix~\ref{app:force-balance}), the dimensionless local pressure-drag field $q(x,y)$ can be written as

\begin{equation}
q(x,y) = {p_R}\left( {x,y} \right){\left[ {{h_x}\left( {x,y} \right)} \right]_ + },
\label{eq:2.3}
\end{equation}
where $p_{R}$ is the dimensionless pressure coefficient, ${h_x} = \partial h/\partial x$ is the streamwise gradient with the positive-part operator $[\phi]_+ = \max(\phi, 0)$ for any quantity $\phi$ restricting the modelled pressure drag to windward-facing surface elements $(h_{x}>0)$, following the approximation adopted by \citet{ZGFMKJQYU} and \citet{ZCWG9IM7P} assuming that leeward pressure recovery has a negligible influence on $k_{s}$ prediction for the surfaces examined.

A previous study by \citet{ZCWG9IM7P} has shown that the local pressure field depends on the surface orientation and sheltering effect: upstream topography partially shields downstream elements from the approaching flow, thereby attenuating their pressure response. Accordingly, the dimensionless pressure coefficient is expressed as

\begin{equation}
{p_R}\left( {x,y} \right) = {C_M}{E_s}\left( {x,y} \right){p_{\mathrm{ref}}}\left( {x,y} \right),
\label{eq:2.4}
\end{equation}
where $E_{s}$ is the sheltering factor, $p_{\mathrm{ref}}$ is the orientation-dependent pressure-response function, and $C_{M}$ is a globally calibrated pressure amplitude coefficient. Viscous drag is not modelled explicitly. In the fully rough regime, where pressure drag dominates \citep{Z8N4XRX3W}, its contribution is absorbed on average into the calibrated coefficients $C_{M}$ and $a_{R}$ (the latter scales the reference height, \S\ref{sec:reference-height}); surface-to-surface variations in the viscous share, which are expected to be largest for low-slope surfaces, are therefore not represented and contribute to the prediction error. The full-data-fit residuals nevertheless show no trend with the streamwise effective slope $ES_x$ (Spearman rank correlation $0.00$ between $ES_x$ and $\ln(\hat k_s/k_s)$; Supplementary Table S1), and the 22 lowest-slope cases ($ES_x<0.15$) are, if anything, overpredicted (median $\hat k_s/k_s=1.21$), opposite to the underprediction expected from a missing viscous contribution. The following sections define these components from the surface geometry.

\subsubsection{Upstream sheltering effect}

The present model represents the sheltering effect using the streamwise backward-horizon construction employed in the wind-shade method \citep{ZCWG9IM7P}, but replaces its binary exposed–sheltered classification with a continuous measure of flow accessibility.

For each surface location $(x, y)$, the local upstream horizon slope $\tan\beta$ is defined as the maximum positive apparent slope between that location and all upstream points along the same streamwise profile:

\begin{equation}
\tan\beta\left( {x,y} \right) = \mathop {\max }\limits_{\xi  \in \mathcal{S}} \left\{ {\frac{{{{\left[ {h\left( {x - \xi ,y} \right) - h\left( {x,y} \right)} \right]}_ + }}}{\xi }} \right\},
\label{eq:2.6}
\end{equation}
where $\xi{} > 0$ is the upstream distance, $\mathcal{S}$ denotes the set of sampled upstream locations and $\beta{}$ is the backward-horizon angle (see figure~\ref{fig:1}(\textit{a})). The maximisation reflects the fact that upstream blockage is governed by the feature subtending the largest apparent angle rather than necessarily by the nearest or highest upstream point.

In the wind-shade model, sheltering is imposed through the Heaviside function $F^{\mathrm{sh}} = H_{f}(\theta{}-\beta{})$, which classifies a location as fully exposed for $\beta{}<\theta{}$ and fully sheltered for $\beta{}\geq \theta{}$. Here $\theta{}$ represents a characteristic turbulence-spreading angle. Although this construction provides an efficient geometric approximation, its binary distinction oversimplifies the sheltering effect, whose strength varies continuously with the upstream blockage level \citep{ZWHS8HJ65,ZAMU97F24}. These observations motivate introducing a continuous dimensionless blockage parameter:

\begin{equation}
B\left( {x,y} \right) = \frac{{\tan \beta \left( {x,y} \right)}}{{\tan \theta }}.
\label{eq:2.7}
\end{equation}
This parameter is then mapped to a bounded continuous sheltering factor:

\begin{equation}
{E_s}\left( {x,y} \right) = {\left[ {1 + {B^2}\left( {x,y} \right)} \right]^{ - 1/2}}.
\label{eq:2.8}
\end{equation}
This formulation satisfies the prescribed limiting behaviour: $E_{s}\to 1$ as $B\to 0$, corresponding to negligible blockage, whereas $E_{s}\to 0$ as $B\to \infty$, corresponding to strong sheltering. Across the intermediate regime $B=O(1)$, the inverse-square-root form (similar to the equation (3.2) of \citet{ZCWG9IM7P}, which models the transition of the viscous sheltering factor between the hydraulically smooth and fully rough limits) provides a smooth, monotonic interpolation between these limits without introducing an additional calibration parameter.

\begin{figure}[htbp]
\centering
\includegraphics[width=\linewidth,height=0.60\textheight,keepaspectratio]{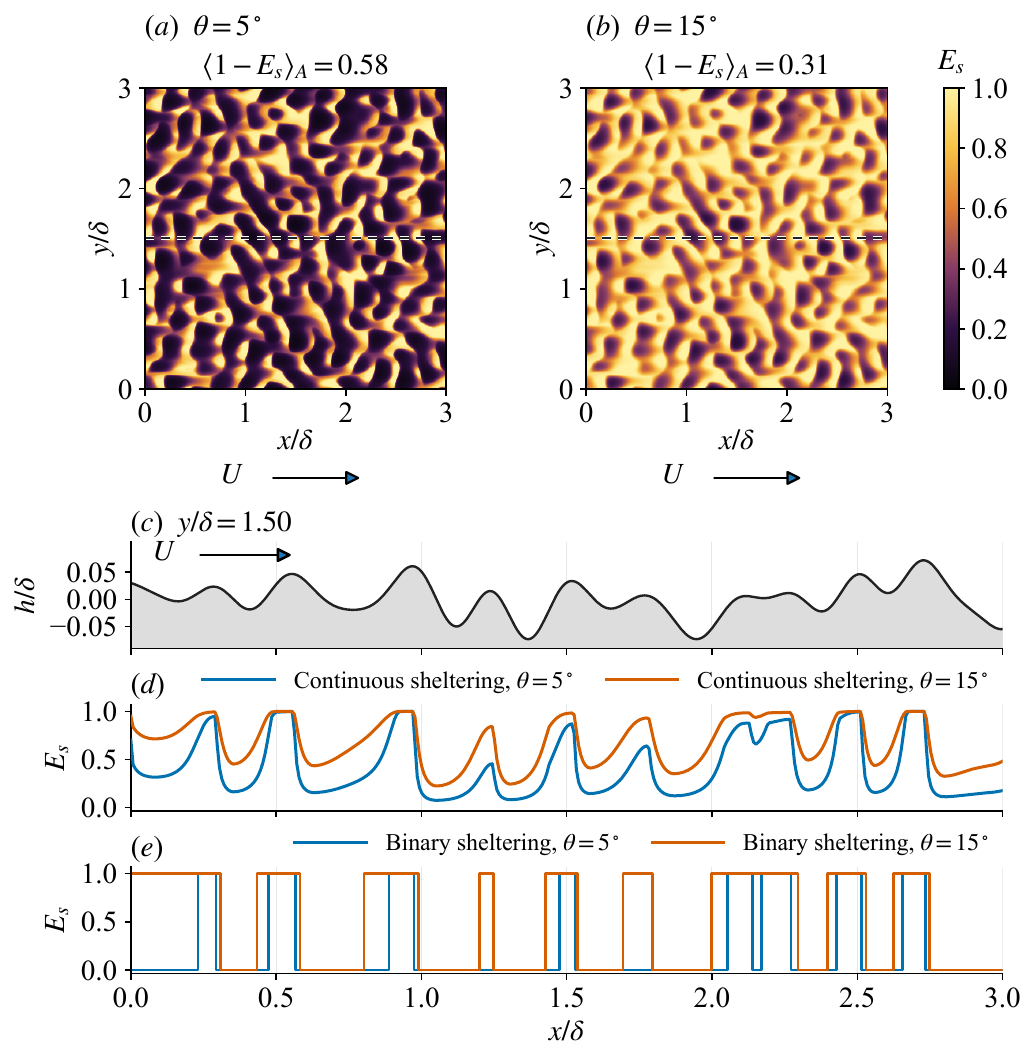}
\caption{Surface elevation and its sheltering regions for turbulence-spreading angles $\theta{} = 5^{\circ}$ $(a)$ and $15^{\circ}$ $(b)$. $(c)$ Surface-height profile $h/\delta$ at streamwise centreline $(y/\delta =1.50)$. Streamwise distributions of $E_s$ along the same profile obtained using $(d)$ continuous and $(e)$ binary sheltering for both turbulence-spreading angles. The surface corresponds to the irregular near-Gaussian roughness reported by \citet{ZGG4PPJJX}. The axes are normalised by the channel half-height $\delta$ to preserve the relative geometric scales and surface slopes.}\label{fig:2}
\end{figure}

The resulting sheltering factor $E_{s}$ thus provides a continuous, geometry-based measure of upstream sheltering. Following \citet{ZCWG9IM7P}, the turbulence-spreading angle is set to $\theta{}=10^{\circ}$ in the baseline model. Its influence on the predicted roughness is examined through the parameter-sensitivity analysis in \S\ref{sec:sensitivity}, while figure~\ref{fig:2} illustrates the spatial variation of $E_{s}$ with different values of $\theta{}$ over a representative rough surface (the irregular near-Gaussian roughness from \citet{ZGG4PPJJX}). Figure~\ref{fig:2}(\textit{a}--\textit{b}) shows that the sheltering effect strengthens as $\theta{}$ decreases, with the area-averaged sheltering intensity $\left\langle 1 - E_s \right\rangle_A$ increasing from 0.31 at $\theta{}=15^{\circ}$ to 0.58 at $\theta{}=5^{\circ}$, compared with an increase from 0.49 to 0.78 for binary sheltering ($E_s=1$ for $\beta{}<\theta{}$ and otherwise $E_s=0$). Furthermore, the streamwise comparison in figure~\ref{fig:2}(\textit{c}--\textit{d}) shows that surface crests and valleys generally correspond to weaker and stronger sheltering, respectively, indicating the geometric dependence of the sheltering effect. Figure~\ref{fig:2}(\textit{d}--\textit{e}) further illustrates that continuous sheltering produces gradual spatial variations in $E_s$, whereas binary sheltering introduces abrupt transitions between fully sheltered and exposed regions, thereby neglecting intermediate levels of sheltering.

\subsubsection{Orientation-dependent local pressure response}\label{sec:orientation}

\begin{figure}[htbp]
\centering
\includegraphics[width=\linewidth,height=0.35\textheight,keepaspectratio]{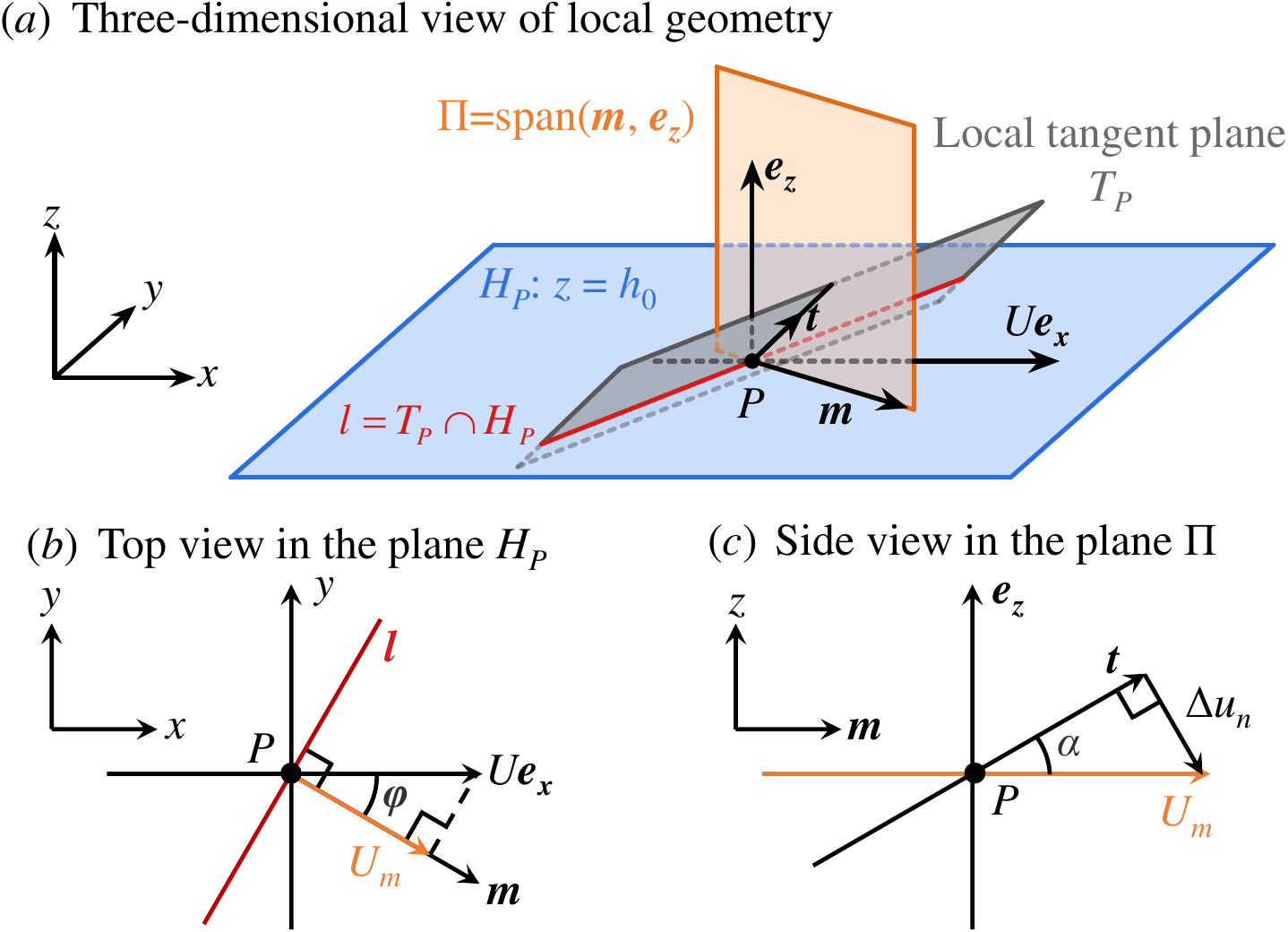}
\caption{Geometrical construction used to define the local surface orientation and the associated velocity projections at a surface point $P$. $(a)$ Three-dimensional view, $(b)$ top view, and $(c)$ side view. The horizontal plane $H_{P}$: $z = h_{0}$ passes through $P$, and its intersection with the local tangent plane $T_{P}$ defines the line $l = T_{P}\cap H_{P}$. $\rmDelta{}u_{n}$ is the velocity component normal to the local tangent plane.}\label{fig:3}
\end{figure}

The orientation-dependent pressure response of an exposed surface facet is formulated from the momentum change associated with flow deflection over a locally inclined surface. As shown in figure~\ref{fig:3}, consider a point $P(x_{0}, y_{0}, h_{0})$. The local topography is represented by its tangent plane $T_{P}$ \citep{ZCWG9IM7P}:

\begin{equation}
z - {h_0} = {h_x}\left( {{x_0},{y_0}} \right)\left( {x - {x_0}} \right) + {h_y}\left( {{x_0},{y_0}} \right)\left( {y - {y_0}} \right).
\label{eq:2.9}
\end{equation}

The local tangent-plane orientation is characterised by two angles: the inclination angle $\alpha{}$, which quantifies the local surface slope, and the azimuthal angle $\varphi{}$, measured between the mean-flow direction and the unit vector $\boldsymbol{m}$ along the horizontal projection of the steepest-ascent unit vector $\boldsymbol{t}$. The relevant geometric quantities can be expressed as

\begin{equation}
\boldsymbol{m}=\frac{\nabla_h h}{\lvert\nabla_h h\rvert},\;
\alpha=\arctan\!\left(\lvert\nabla_h h\rvert\right),\;
\varphi=\arccos\!\left(\boldsymbol{e}_x\cdot\boldsymbol{m}\right),\;
\boldsymbol{t}=\cos\alpha\,\boldsymbol{m}+\sin\alpha\,\boldsymbol{e}_z,
\label{eq:2.10}
\end{equation}
where ${\nabla _h} = \left( {{\partial _x},{\partial _y}} \right)$ is the horizontal gradient operator, and $\boldsymbol{e}_x$ and $\boldsymbol{e}_z$ are the streamwise and wall-normal unit vectors, respectively. Where $\lvert\nabla_h h\rvert=0$, $\boldsymbol{m}$ and $\varphi$ are undefined; since $[h_x]_+=0$ there, such points carry no modelled drag.

At a solid rough wall, the no-penetration condition requires the velocity component normal to the local tangent plane to vanish. The resulting change in the normal momentum flux of the incident flow is balanced by the pressure force. 
Applying the momentum theorem (Appendix~\ref{app:momentum}) therefore yields the local pressure-response function as

\begin{equation}
{p_{\mathrm{ref},0}} = \sin \alpha {\left( {{{[\cos \varphi ]}_ + }} \right)^2}.
\label{eq:2.17}
\end{equation}

For small slopes, $\sin \alpha  \simeq \alpha$ and $[h_x]_+ \simeq \alpha[\cos\varphi]_+$, so that $p_{\mathrm{ref},0}[h_x]_+ \simeq \alpha^2[\cos\varphi]_+^3$. Thus, the resulting pressure-drag contribution scales quadratically with the surface slope in the small-slope limit, consistent with the classical small-slope pressure-drag relationship \citep{ZPN4GX7WT,ZAV8RLWAB}.

\subsubsection{Pressure correction based on the height-autocorrelation scale}

Equation \eqref{eq:2.17} describes the pointwise pressure response associated with the local surface orientation. For multiscale roughness, however, fine-scale surface variations may strongly increase the local slope without producing a commensurate increase in drag \citep{ZJAQ9DXVA}. This disparity highlights the scale dependence of roughness-induced drag, whereby the drag contribution of a local gradient also depends on the spatial scale and organisation of the surrounding morphology, rather than its magnitude alone \citep{ZBGFUJUC8,ZZLZXKXR5}. This motivates introducing a spatially filtered representation of the surface, which is then combined with the original topography to account for the influence of larger-scale morphology on the local pressure response.

The filtering scale is determined from the normalised two-point height autocorrelation at streamwise and spanwise separations $r_x$ and $r_y$, which characterises the spatial persistence of surface height variations:

\begin{equation}
{\rho _h}\left( {r_x,r_y} \right) = \frac{{{{\left\langle {\tilde h\left( {x,y} \right)\tilde h\left( {x + r_x,y + r_y} \right)} \right\rangle }_A}}}{{k_{{\text{rms}}}^2}}.
\label{eq:2.18}
\end{equation}
It is evaluated with periodic shifts of $\tilde h$ (Appendix~\ref{app:drm-discretisation}).

In each direction in which the surface height varies, the corresponding streamwise and spanwise height-autocorrelation lengths $L_x^h$ and $L_y^h$ are defined from the first $\mathrm{e}^{-1}$ crossings:

\begin{equation}
{\rho _h}\left( {L_x^h,0} \right) = {\rho _h}\left( {0,L_y^h} \right) = {{\text{e}}^{ - 1}}.
\label{eq:2.19}
\end{equation}
Unlike one-point quantities such as $k_{\mathrm{rms}}$, skewness or effective slope, the autocorrelation lengths characterise the spatial persistence of surface elevation fluctuations. Such two-point information has been shown to distinguish rough surfaces having similar one-point statistics but different spatial organisations and drag characteristics \citep{ZKICCXX68,ZDYFKIKK6}. The $\mathrm{e}^{-1}$ criterion is also a commonly adopted definition of the characteristic correlation length in surface analysis \citep{Z5H96GNVQ,ZSWND2DG9,ZP8C7XTSE,ZF27KTC8U}.

An auxiliary correlation-scale surface is then constructed using anisotropic Gaussian filtering, which is widely used for scale separation in surface analysis \citep{ZZTSE5NRB,ZRBTBQEKD,Z7LN48LMR,ZMQS69Z2L}. The filtered topography and Gaussian kernel are defined as follows:

\begin{equation}
{h_L}\left( {x,y} \right) = \iint {{G_{L_x^h,L_y^h}}\left( {x' ,y' } \right)h\left( {x - x' ,y - y' } \right){\text{d}}x' {\text{d}}y' },
\label{eq:2.20}
\end{equation}

\begin{equation}
{G_{L_x^h,L_y^h}}\left( {x' ,y' } \right) = \frac{1}{{2\pi L_x^hL_y^h}}\exp \left( { - \frac{1}{2}\left( {\frac{{{x'^2}}}{{{{\left( {L_x^h} \right)}^2}}} + \frac{{{y'^2}}}{{{{\left( {L_y^h} \right)}^2}}}} \right)} \right),
\label{eq:2.21}
\end{equation}
where ${G_{L_x^h,L_y^h}}\left( {x' ,y' } \right)$ is the anisotropic Gaussian kernel, and the Gaussian widths are specified by the height-autocorrelation lengths in equation \eqref{eq:2.19}; $x'$ and $y'$ are the streamwise and spanwise spatial offsets from the kernel centre, respectively. For spanwise-invariant surfaces (class D), spanwise Gaussian filtering leaves the height field unchanged and is therefore omitted. Consistently, the spanwise height autocorrelation remains unity at all lags, and no finite $L_y^h$ can be defined (Appendix~\ref{app:drm-discretisation}).

Applying the derivation of \S\ref{sec:orientation} to the filtered topography $h_{L}$ gives the corresponding correlation-scale pressure response function:
\begin{equation}
{p_{\mathrm{ref},L}} = \sin {\alpha _L}{\left( {{{[\cos {\varphi _L}]}_ + }} \right)^2},
\label{eq:2.22}
\end{equation}
where $\alpha{}_{L}$ and $\varphi{}_{L}$ are obtained from the gradients of $h_{L}$ in the same manner as $\alpha{}$ and $\varphi{}$ are obtained from the original surface in \S\ref{sec:orientation}.

The quantities $p_{\mathrm{ref},0}$ and $p_{\mathrm{ref},L}$ therefore describe the same local pressure-supporting geometry at two complementary spatial supports: the former retains the pointwise surface orientation, whereas the latter represents the orientation sustained by the surrounding morphology over the intrinsic correlation scale. The two scale-conditioned responses are coupled through their geometric mean:
\begin{equation}
{p_{\mathrm{ref}}} = \sqrt {{p_{\mathrm{ref},0}}{p_{\mathrm{ref},L}}}  = \sqrt {\sin \alpha \sin {\alpha _L}} {\left[ {\cos \varphi } \right]_ + }{\left[ {\cos {\varphi _L}} \right]_ + }.
\label{eq:2.23}
\end{equation}
This coupling form satisfies the required limiting behaviour: it retains the common response when the two representations agree and vanishes when either representation provides no pressure-supporting orientation, thereby imposing a scale-consistency constraint that a strong pointwise pressure response is retained only when it is supported by the surrounding morphology at the correlation scale. This coupling also preserves the quadratic small-slope scaling derived above, and its influence is assessed against alternative averaging rules in \S\ref{sec:sensitivity}.

\subsection{From the local drag field to the prediction of $k_{s}$}

Substituting the local pressure-response function in equation~\eqref{eq:2.23} into equations~\eqref{eq:2.4} and \eqref{eq:2.3} yields the dimensionless local pressure-drag field

\begin{equation}
\begin{aligned}q\left( {x,y} \right) = {}&{C_M}{E_s}\left( {x,y} \right)\sqrt {\sin \alpha \left( {x,y} \right)\sin {\alpha _L}\left( {x,y} \right)} \\ &\quad\times {\left[ {\cos \varphi \left( {x,y} \right)} \right]_ + }{\left[ {\cos {\varphi _L}\left( {x,y} \right)} \right]_ + }{\left[ {{h_x}\left( {x,y} \right)} \right]_ + }\end{aligned}.
\label{eq:2.24}
\end{equation}
Its area-averaged magnitude characterises the overall modelled pressure drag, whereas its wall-normal distribution identifies where the associated drag is concentrated within the roughness layer. These two properties are used to determine $U_R^ +$ and $L_{R}$, as detailed below.

\subsubsection{Integrated drag and reference velocity}

The area-averaged dimensionless drag magnitude is defined as

\begin{equation}
M = \frac{1}{A}\iint_A {q\left( {x,y} \right){\text{d}}A}.
\label{eq:2.25}
\end{equation}
Combining equations \eqref{eq:2.25} and \eqref{eq:A:1.6} immediately gives
\begin{equation}
U_R^ +  = {M^{ - 1/2}}.
\label{eq:2.26}
\end{equation}
The magnitude $M$ includes the global amplitude coefficient $C_{M}$ through $q$. This coefficient provides an effective adjustment for unresolved contributions to the total wall stress, including leeward pressure recovery, spatial variations in the incident velocity and, together with $a_R$, the viscous stress discussed in \S\ref{sec:local-drag}.

\subsubsection{Drag-weighted vertical distribution and reference height}\label{sec:reference-height}

The reference height $L_{R}$ is constructed as the vertical separation between the effective level of roughness-drag action and the upper extent of the drag-carrying roughness. \citet{ZZJ3JI7VQ} interpreted the zero-plane displacement $d$ as the centroid of the surface-drag distribution, providing a mechanical basis for the lower reference level. For regular roughness, \citet{Z24RMQ9KR} further examined the distance between the roughness crest and the drag centroid in relation to the flow structure within the roughness sublayer. A similar displacement-adjusted length scale arises in canopy-flow theory. In the mixing-length framework of \citet{Z8SQ8I256}, the mixing length at the representative canopy height $h_{m}$ is given by
\begin{equation}
{l_m} = \kappa \left( {{h_m} - d} \right).
\label{eq:2.27}
\end{equation}
This relation identifies the separation between the canopy top and the effective drag-action level as a characteristic scale for turbulent momentum transfer. Related canopy studies likewise associate this distance with the vertical scale of momentum transfer within and above vegetation canopies  \citep{Z7ZZMUPRL,ZYF77YGUC}. Together, these studies provide a physical basis for constructing a vertical height scale from the difference between an upper reference elevation and the drag centroid.

\begin{figure}[htbp]
\centering
\includegraphics[width=\linewidth,height=0.70\textheight,keepaspectratio]{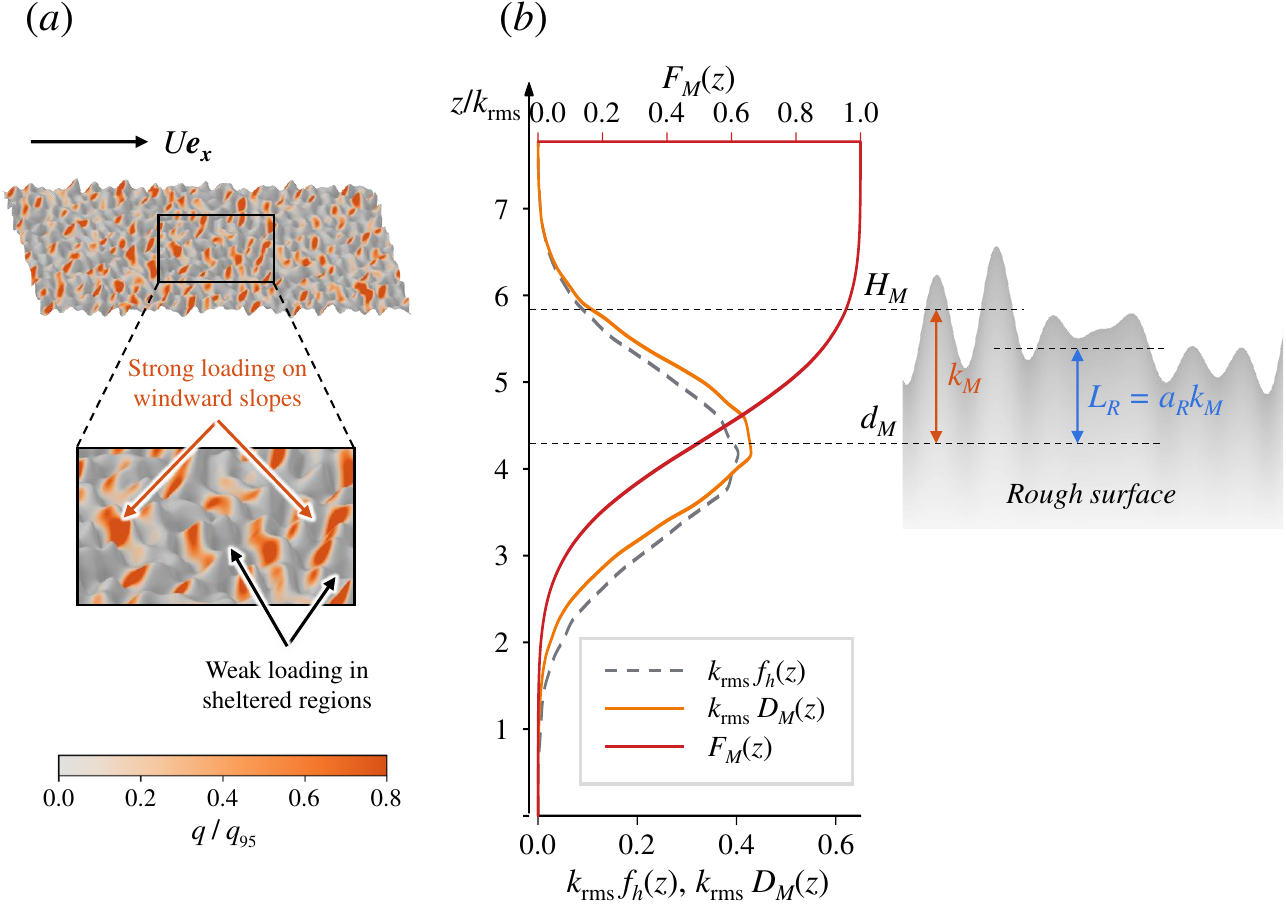}
\caption{Spatial distribution of the modelled local drag and construction of the drag-derived vertical scales. $(a)$ Normalised local drag $q/q_{95}$ over a representative rough surface \citep{ZGG4PPJJX}, where $q_{95}$ is the 95th percentile of $q$; $(b)$ vertical distributions of surface height and local drag. ${f_h}\left( z \right) = \frac{1}{A}\iint_A {\delta_{\mathrm{D}} \left( {z - h\left( {x,y} \right)} \right)}{\text{d}}A$ is the probability density function of the rough surface height.}\label{fig:4}
\end{figure}

For irregular rough surfaces, however, a geometrically prescribed upper elevation can be governed by a few isolated peaks, whereas the overall drag depends on the combined contributions of features at different elevations \citep{ZCY6NBEPK}. The present formulation therefore retains the drag centroid as the lower reference level while determining the effective upper elevation from the cumulative distribution of modelled pressure drag. In this way, the reference height reflects the vertical extent of drag-carrying roughness rather than its maximum geometric height.
To this end, as shown in figure~\ref{fig:4}, the normalised wall-normal drag distribution is defined as
\begin{equation}
{D_M}\left( z \right) = \frac{1}{{AM}}\iint_A {q\left( {x,y} \right){\delta_{\mathrm{D}}} \left( {z - h\left( {x,y} \right)} \right){\text{d}}A},
\label{eq:2.28}
\end{equation}
where $\delta_{\mathrm{D}}(\cdot )$ is the Dirac delta function. By construction, $\int_{ - \infty }^\infty  {{D_M}\left( z \right){\text{d}}z = 1}$.

The quantity $D_{M}(z)\,\mathrm{d}z$ therefore represents the fraction of the total modelled pressure drag acting within the elevation interval $[z, z+\mathrm{d}z]$. The lower elevation of the reference height, i.e. the drag-centroid height, is obtained from the first moment of $D_{M}$,

\begin{equation}
{d_M} = \frac{{\int_{ - \infty }^\infty  {z{D_M}\left( z \right)} {\text{d}}z}}{{\int_{ - \infty }^\infty  {{D_M}\left( z \right)} {\text{d}}z}}.
\label{eq:2.29}
\end{equation}
The quantity $d_{M}$ is the elevation of the resultant of the modelled drag distribution and, under the fully rough regime where pressure drag dominates, provides a pressure-based estimate of the effective drag-action height.
The corresponding upper elevation should identify the upper extent of the drag-carrying roughness, which can be defined by the height below which a prescribed fraction of the total modelled pressure drag is concentrated. Accordingly, the cumulative drag distribution is introduced as
\begin{equation}
{F_M}\left( z \right) = \int_{ - \infty }^z {{D_M}\left( \zeta  \right)} {\text{d}}\zeta,
\label{eq:2.30}
\end{equation}
and the upper elevation $H_{M}$ is determined as the corresponding quantile,
\begin{equation}
{H_M} = \inf \left\{ z : {F_M}\left( z \right) \ge \eta \right\},
\label{eq:2.31}
\end{equation}
which reduces to $F_M(H_M)=\eta$ when $F_M$ is continuous and remains defined when $D_M$ contains concentrated contributions, for example at the crest and foot of vertical faces (Appendix~\ref{app:stencil-resolution}).
A high quantile of the cumulative drag is used to prevent an isolated high-elevation feature from controlling the characteristic scale. Consistent with 95th-percentile definitions used in topographic characterisation to obtain robust upper-height elevations \citep{Z7CHJ3VFM,ZT69M5ZB5}, $\eta{} = 0.95$ is adopted here. The specific value remains empirical, and its influence on model predictions is examined in the sensitivity analysis of \S\ref{sec:sensitivity}.

The drag-conditioned lower and upper elevations therefore define the vertical drag-distribution scale (figure~\ref{fig:1}(\textit{b})):
\begin{equation}
{k_M} = {H_M} - {d_M}.
\label{eq:2.32}
\end{equation}
Following the length-scale construction $l_{m}$ discussed above, the reference height entering the fully rough logarithmic law is defined as
\begin{equation}
{L_R} = {a_R}\left( {{H_M} - {d_M}} \right) = {a_R}{k_M},
\label{eq:2.33}
\end{equation}
where $a_{R}$ is an adjustable global length coefficient. Because a high quantile of a distribution need not exceed its mean in general, the construction requires $H_M>d_M$, together with $M>0$ for equation \eqref{eq:2.26}; both conditions hold with margin for all 260 cases considered here (smallest $k_M/k_{\mathrm{rms}}=0.33$ and smallest $M=0.05$; Supplementary Table S1). The resulting $L_{R}$ thus provides a matching height derived from the wall-normal distribution of modelled pressure drag, complementing the drag magnitude used to determine the reference velocity.

\subsubsection{Equivalent sand-grain roughness prediction}

Substituting the reference velocity in equation~\eqref{eq:2.26} and the reference height in equation~\eqref{eq:2.33} into the fully rough logarithmic relation \eqref{eq:2.2} yields the final DRM prediction (figure~\ref{fig:1}(\textit{c}))
\begin{equation}
\frac{{{k_s}}}{{{k_{{\text{rms}}}}}} = {a_R}\frac{{{k_M}}}{{{k_{{\text{rms}}}}}}\exp \left( {\kappa \left( {{B_s} - {M^{ - 1/2}}} \right)} \right).
\label{eq:2.34}
\end{equation}
Throughout this study, $\kappa = 0.40$ and $B_s = 8.50$ are used. The DRM contains two globally calibrated coefficients, $C_{M}$ and $a_{R}$, and exhibits several geometric invariance and scale-covariance properties. Translations of the coordinate origin and the spanwise reflection $h(x,y)\mapsto h(x,-y)$ leave the predicted $k_{s}$ invariant. Under uniform geometric scaling, local surface orientations, sheltering effects and the dimensionless drag magnitude $M$ remain unchanged, while $k_{M}, L_{R}$ and $k_{s}$ scale proportionally, preserving $k_{s}/k_{\mathrm{rms}}$.

\FloatBarrier
\section{Results}\label{sec:results}

\subsection{Database coverage and roughness parameter space}

\begin{figure}[htbp]
\centering
\includegraphics[width=\linewidth,height=0.70\textheight,keepaspectratio]{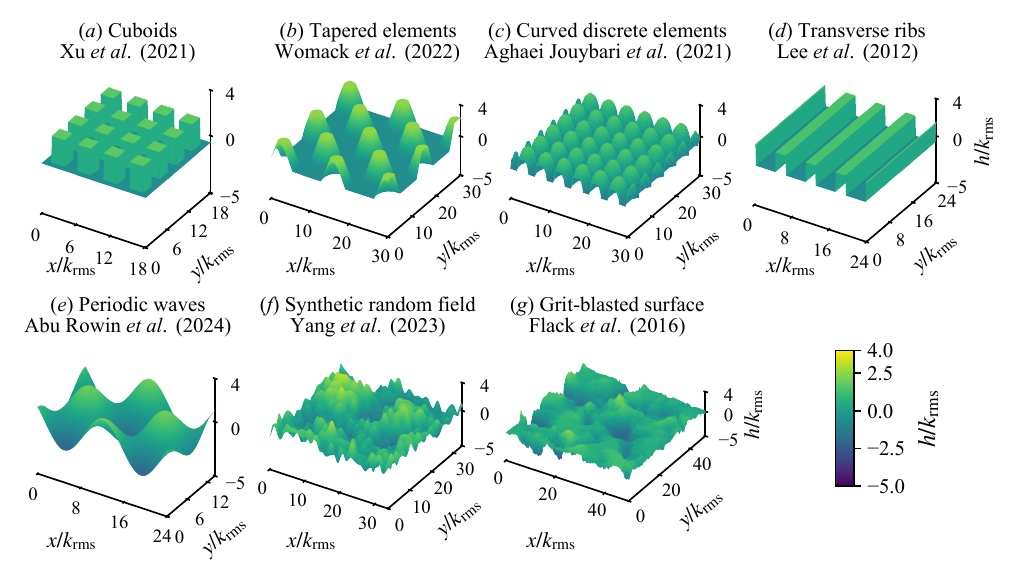}
\caption{Representative height fields for the seven roughness morphology classes (A--G) listed in table~\ref{tab:2}.}\label{fig:5}
\end{figure}

The benchmark comprises 260 surface cases spanning seven morphology classes (table~\ref{tab:2}), with representative height fields shown in figure~\ref{fig:5}. Classes A--C contain discrete roughness elements of different geometries, class D transverse ribs, class E sinusoidal and periodic waves, class F synthetic continuous random surfaces, and class G real-origin engineering and biological surfaces. Collectively, these classes encompass substantial variations in frontal geometry, height asymmetry, spatial persistence and directional organisation, providing a basis for assessing model transferability across distinct surface morphologies.

\begin{table}
\centering
\footnotesize\setlength{\tabcolsep}{3.5pt}
\newcommand{\srcrow}[1]{\multicolumn{12}{@{}>{\raggedright\arraybackslash\leftskip=1.2em}p{\linewidth}@{}}{\scriptsize #1}}
\begin{tabularx}{\linewidth}{@{}>{\raggedright\arraybackslash\hangindent=1.2em\hangafter=1}X r r@{--}l r@{--}l r@{--}l r@{--}l r@{--}l@{}}
\toprule
Class and surface type & $N$ & \multicolumn{2}{c}{$k_{s}/k_{\mathrm{rms}}$} & \multicolumn{2}{c}{$ES_{x}$} & \multicolumn{2}{c}{$S_{k}$} & \multicolumn{2}{c}{$K_{u}$} & \multicolumn{2}{c@{}}{$k_{\mathrm{rms}}^{+}$} \\[4pt]
\midrule
A\enspace Cubes and cuboids & 27 & 2.11 & 15.33 & 0.08 & 0.72 & 0.44 & 4.69 & 1.31 & 23.04 & 5.98 & 330.09 \\
\srcrow{\citealt{ZCPVF5XSN,ZCY6NBEPK,ZDDDZDP5T,Z52TSV429,ZPF588BG2,ZABLYU4DA,ZS3RBHR63,Z79MKL5MJ}} \\ \addlinespace[4pt]
B\enspace Pyramidal, conical-frustum and curved-sided tapered elements & 55 & 3.29 & 16.38 & 0.07 & 0.99 & $-$0.36 & 4.09 & 1.50 & 19.20 & 7.36 & 82.30 \\
\srcrow{\citealt{ZZPCZZWWI,ZNKSTZN77,ZCEWZ94IY,Z7FUQVURC,ZLTXUVZ2A}} \\ \addlinespace[4pt]
C\enspace Cylindrical and ellipsoidal elements & 19 & 4.35 & 12.18 & 0.22 & 0.83 & 0.30 & 2.14 & 1.72 & 7.29 & 16.00 & 93.32 \\
\srcrow{\citealt{Z79MKL5MJ,Z725UX5E8}} \\ \addlinespace[4pt]
D\enspace Transverse ribs & 29 & 5.27 & 19.31 & 0.04 & 0.99 & 0.00 & 6.71 & 1.80 & 46.02 & 10.26 & 46.05 \\
\srcrow{\citealt{Z6XID3WEC,ZPTND2QK4,ZPF588BG2,ZK7IK7XXE}} \\ \addlinespace[4pt]
E\enspace Sinusoidal and periodic waves & 12 & 2.05 & 8.73 & 0.16 & 0.72 & 0.00 & 0.60 & 2.24 & 2.44 & 20.70 & 47.05 \\
\srcrow{\citealt{Z97N8T76H,ZD9BF2LUQ,Z87J9BR8K,ZHEKHVDRP,ZIYK2NHKU}} \\ \addlinespace[4pt]
F\enspace Synthetic continuous random surfaces & 110 & 1.84 & 18.67 & 0.11 & 1.10 & $-$2.24 & 3.42 & 2.75 & 14.49 & 9.74 & 49.30 \\
\srcrow{\citealt{ZM9FHC6AX,Z7HEXBP9M,ZNA738987,ZGG4PPJJX,ZYX6UDQJV,ZZLZXKXR5}} \\ \addlinespace[4pt]
G\enspace Real-origin engineering and biological surfaces & 8 & 2.88 & 9.90 & 0.22 & 0.52 & $-$1.44 & 2.57 & 3.03 & 9.35 & 9.03 & 115.18 \\
\srcrow{\citealt{Z4FW77FFK,ZPDBRXRNK,ZKMX6P2P5,ZDLVKWFBY,ZT5DHN37I}} \\ \addlinespace[6pt]
\midrule
Total & 260 & 1.84 & 19.31 & 0.04 & 1.10 & $-$2.24 & 6.71 & 1.31 & 46.02 & 5.98 & 330.09 \\
\bottomrule
\end{tabularx}
\caption{Morphology classes, number of cases $N$, ranges (minimum--maximum) of roughness descriptors and literature sources (second line of each entry) for the roughness database. $ES_x=\langle\lvert h_x\rvert\rangle_A$ denotes the streamwise effective slope, $S_k=\langle\tilde h^3\rangle_A/k_{\mathrm{rms}}^3$ the skewness, $K_u=\langle\tilde h^4\rangle_A/k_{\mathrm{rms}}^4$ the kurtosis and $k_{\mathrm{rms}}^{+}=k_{\mathrm{rms}}u_{\tau}/\nu$, with $\nu$ the kinematic viscosity. Values for individual cases are listed in Supplementary Table S1.}\label{tab:2}
\end{table}

The reference $k_{s}/k_{\mathrm{rms}}$ spans 1.84--19.31, with substantial overlap among classes. Commonly used geometric descriptors likewise overlap across morphologically distinct surfaces, indicating that a small set of global statistics may not fully distinguish their drag effects. The database is also unevenly distributed across classes A--G (27, 55, 19, 29, 12, 110 and 8 cases, respectively). Synthetic random surfaces dominate the database, whereas real-origin surfaces are sparsely represented, reflecting the greater availability of artificial than engineering-relevant roughness data.

All cases were taken from studies reporting $k_s$ for fully rough conditions. Evaluated from the tabulated $k_{\mathrm{rms}}^{+}$ and the reference $k_s/k_{\mathrm{rms}}$, the roughness Reynolds number $k_s^+=k_su_\tau/\nu$ exceeds 70 for 252 of the 260 cases (Supplementary Table S1). The remaining eight cases \citep{Z52TSV429,ZPDBRXRNK,Z4FW77FFK,ZPF588BG2,ZNKSTZN77,ZDLVKWFBY} have $k_s^+<70$, for which their classification as fully rough is supported by case-specific evidence from the original literature (Supplementary Note S1).

\subsection{Calibration and leave-one-class-out evaluation}

In the DRM, only $C_{M}$ and $a_{R}$ are globally calibrated; the constants $\kappa$ and $B_s$, the sheltering angle $\theta$, the upper cumulative-drag quantile $\eta$ and the coupling rule are fixed beforehand (\S\ref{sec:method} and \S\ref{sec:sensitivity}). Let $K_{i} = (k_{s}/k_{\mathrm{rms}})_{i}$ and ${\hat K_i}$ denote the reference and predicted values, respectively. Calibration minimises the mean squared logarithmic accuracy ratio \citep{ZDQ3QICWU}:
\begin{equation}
L = \frac{1}{N}\sum\limits_{i = 1}^N {{{\left[ {\ln \left( {\frac{{{{\hat K}_i}}}{{{K_i}}}} \right)} \right]}^2}}.
\label{eq:3.1}
\end{equation}
The objective penalises multiplicative overprediction and underprediction symmetrically, thereby avoiding disproportionate weighting of large reference values and making it appropriate for the broad range of $k_{s}/k_{\mathrm{rms}}$ in the database. Full-data calibration yields $C_{M} = 18.26$ and $a_{R} = 0.30$.

Cross-morphology transfer is assessed by leave-one-class-out cross-validation (LOCO). In each of seven folds, both coefficients are recalibrated using six classes and evaluated on the excluded class, providing a test of model transferability across different surface morphologies. LOCO therefore tests the transferability of the two calibrated coefficients for a fixed model structure. The structural choices (the upper cumulative-drag quantile $\eta$, the sheltering angle $\theta$, the coupling rule and the sheltering form) were specified a priori from physical considerations and previous studies (see \S\ref{sec:method}), and their robustness is examined in \S\ref{sec:sensitivity}. To account for unequal class sizes, prediction errors from both the full-data fit and LOCO are aggregated using inverse-class-size weights \citep{ZLRYJNYUU,ZMUL3Y855,ZG6KA6TL4,Z389VZU22}:
\begin{equation}
{w_i} = 1/{N_{c\left( i \right)}},
\label{eq:3.2}
\end{equation}
\noindent
where $c(i)$ identifies the class of case $i$, and $N_{c(i)}$ is the corresponding class size. Thus $\sum\nolimits_{i:\,c(i)=c} w_i = 1$ for each class.
Performance is quantified by the corresponding class-balanced mean relative error (MRE), root-mean-square error (RMSE), coefficient of determination ($R^2$) and root-mean-square logarithmic error (RMSLE), as defined in Appendix~\ref{app:performance-metrics}.

\subsection{Model performance}

\subsubsection{Predictive accuracy and internal cross-class evaluation}\label{sec:performance}

\begin{figure}[htbp]
\centering
\includegraphics[width=\linewidth,height=0.70\textheight,keepaspectratio]{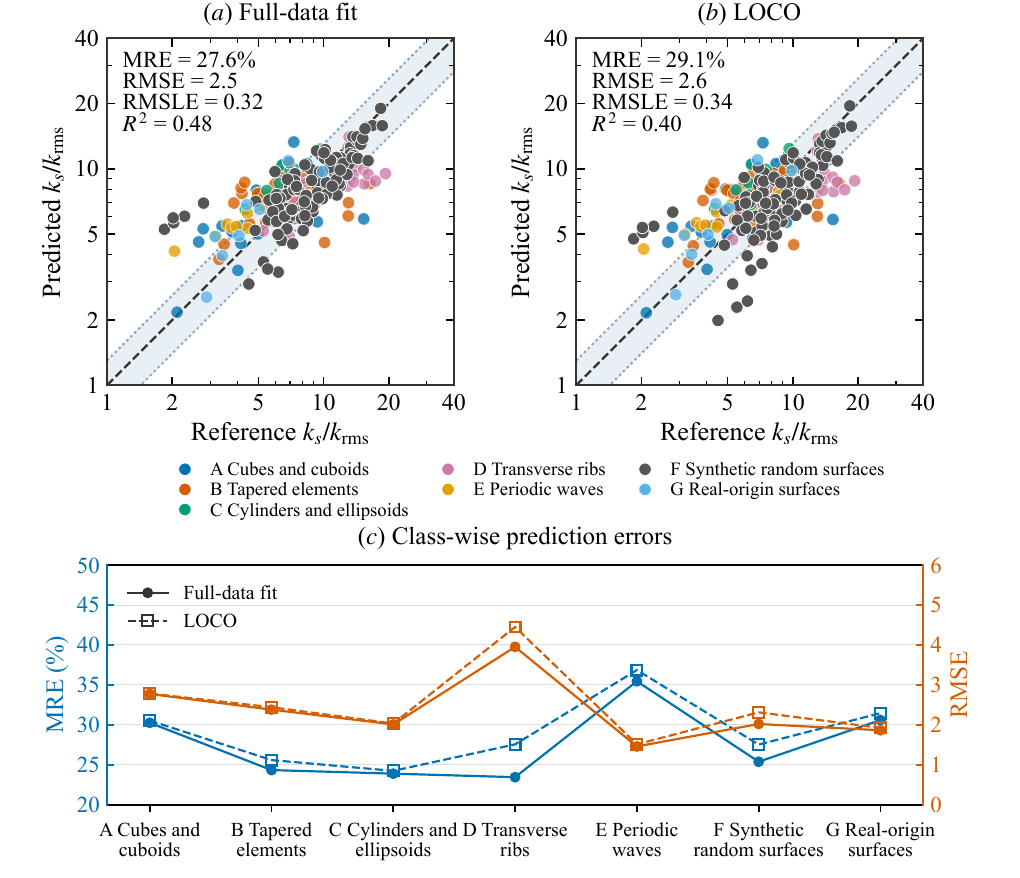}
\caption{Predictive performance of DRM: $(a)$ full-data fit and $(b)$ LOCO, with the dashed line denoting equality and the shaded region the fixed $\pm 30$\% relative-error interval; $(c)$ class-wise predictive errors for the full-data fit and LOCO.}\label{fig:6}
\end{figure}

Figure~\ref{fig:6} compares the predictive performance of the DRM under full-data fit and LOCO. Withholding an entire morphology class from calibration increases the class-balanced MRE from 27.6\% to 29.1\% and reduces $R^{2}$ from 0.48 to 0.40, so the DRM largely retains its accuracy when its two coefficients are calibrated without the target morphology class. To quantify the sampling uncertainty of these class-balanced metrics, the cases were resampled with replacement within each class ($10^4$ stratified bootstrap samples). As shown in tables~\ref{tab:bootstrap_full-data} and~\ref{tab:bootstrap_loco}, for the full-data fit, this gives 95\% confidence intervals (CIs) of 24.0--31.5\% for the MRE (standard deviation 1.9 percentage points), 2.1--2.8 for the RMSE and 0.36--0.58 for $R^2$. The class-balanced RMSLE, which penalises multiplicative over- and underprediction symmetrically, is 0.32 (95\% CI 0.29--0.35), corresponding to a typical multiplicative error factor of about $\exp(0.32)\approx 1.38$. The corresponding LOCO 95\% CIs are 25.4--33.0\%, 2.3--3.0, 0.27--0.51, and 0.31--0.37, respectively, indicating only a modest deterioration relative to the full-data fit. The width of these intervals is governed largely by the small classes: each class G case carries $1/56 \approx 1.8\%$ of the total weight, compared with $1/770 \approx 0.13\%$ for a class F case. Differences in MRE of one or two percentage points between model variants should therefore be interpreted with caution. The LOCO $R^{2}$ of 0.40 indicates that a substantial fraction of the variance in $k_{s}/k_{\mathrm{rms}}$ remains unexplained; for reference, the simple mean-value predictive model gives a LOCO MRE of 56.1\% and $R^{2}$ of $-0.15$ (49.9\% on the 246-case subset used in \S\ref{sec:ablation}, where it serves as baseline C0).

Despite the small LOCO degradation, prediction errors remain morphology dependent. As shown in figure~\ref{fig:6}$(c)$, periodic waves exhibit the largest relative errors, whereas transverse ribs show the largest RMSE and contain several underpredicted cases at high $k_{s}/k_{\mathrm{rms}}$. These class-dependent residuals suggest that some effects of roughness morphology on drag remain incompletely represented by the model, as discussed further in \S\ref{sec:implications}.

Table~\ref{tab:drm-loco-coefficients} summarises the DRM coefficients across the seven LOCO folds. The largest changes occur when class F is excluded, with $C_M$ decreasing from 18.26 to 10.43 and $a_R$ increasing from 0.30 to 0.36. Excluding class D produces the opposite trend, whereas the other folds show more moderate variations. Overall, $C_M$ is more sensitive to the held-out class than $a_R$. The pronounced sensitivity to class F may reflect its dominant representation in the database (110 of 260 surfaces), whose exclusion substantially reduces both morphological coverage and calibration-set size.

Additionally, the contributions of the two DRM components ($M$ and $k_M$, with their case-wise values from the full-data fit provided in Supplementary Table S1) can be examined through their local sensitivities and cross-surface variations. Across the 260 surfaces, the logarithmic sensitivity of $\hat{k}_s$ to $M$ at fixed $k_M$, $\partial \ln \hat{k}_s/\partial \ln M = \kappa U_R^+/2$, ranges from 0.10 to 0.89, compared with unity for $k_M$. To quantify their combined variations, the full-data prediction can be expressed as
\begin{equation}
\ln\left(\frac{\hat{k}_s}{k_{\mathrm{rms}}}\right)
= \ln a_R + X + Z,
\label{eq:3.3}
\end{equation}
where $X=\ln(k_M/k_{\mathrm{rms}})$ and $Z=\kappa(B_s-U_R^+)$. With equal class weights, the variances of $X$ and $Z$ are 0.0980 and 0.0836, respectively, corresponding to 89.0\% and 75.9\% of the total variance. Their covariance contributes a further $-64.9\%$ ($2\mathrm{Cov}(X,Z)=-0.0715$), yielding a total variance of 0.1101. This negative covariance indicates partial compensation between the two contributions across surfaces. One possible physical explanation is the interplay between roughness density and mutual sheltering \citep{ZCPVF5XSN}: increasing element density raises $M$, while stronger sheltering shifts the drag centroid upwards and reduces $k_M$, as illustrated by the cube-array results in \S\ref{sec:mechanistic-consistency}.

Given the larger variance of $X$ and the unit logarithmic sensitivity to $k_M$, we further examine whether $k_M$ alone retains most of the predictive information in the full DRM. To this end, replacing the $M$-dependent factor with a constant $c$ yields the reduced model $\hat{k}_s=c k_M$. Using the same logarithmic least-squares calibration, the full-data fit yields $c=4.61$. The class-balanced MRE increases from 27.6\% to 44.1\% under full-data fit and from 29.1\% to 45.7\% under LOCO, with the full DRM achieving lower errors in all seven held-out classes. The 16.6-percentage-point reduction in LOCO MRE demonstrates that the integrated drag magnitude provides substantial complementary predictive information.

\subsubsection{Sensitivity analysis on model parameters and closure choices}\label{sec:sensitivity}

\begin{table}
\centering
\scriptsize\setlength{\tabcolsep}{1pt}\renewcommand{\arraystretch}{1.12}
\begin{tabular}{@{}>{\centering\arraybackslash}m{0.16\linewidth}>{\centering\arraybackslash}m{0.095\linewidth}>{\centering\arraybackslash}m{0.095\linewidth}>{\centering\arraybackslash}m{0.095\linewidth}>{\centering\arraybackslash}m{0.095\linewidth}>{\centering\arraybackslash}m{0.095\linewidth}>{\centering\arraybackslash}m{0.095\linewidth}>{\centering\arraybackslash}m{0.095\linewidth}>{\centering\arraybackslash}m{0.095\linewidth}@{}}
\toprule
 & Baseline & $\theta{} = 5^{\circ}$ & $\theta{} = 15^{\circ}$ & $\eta{} = 0.90$ & $\eta{} = 0.99$ & $\eta{} = 1.00$ & Arithmetic mean & Harmonic mean \\
\midrule
Full-fit MRE & 27.6 & 27.8 & 27.9 & 28.9 & 29.6 & 53.4 & 31.9 & 29.0 \\
LOCO MRE & 29.1 & 29.1 & 29.3 & 30.2 & 31.3 & 58.0 & 33.2 & 30.3 \\
\bottomrule
\end{tabular}
\caption{Sensitivity of DRM prediction accuracy to the model parameters and closure choices. The baseline denotes the reference model configuration in \S\ref{sec:method} $(\eta{} = 0.95, \theta{} = 10^{\circ}$, geometric mean). In each sensitivity case, only the specified setting is varied, while all other model components are held fixed. Both coefficients are refitted for each setting, and performance is quantified by MRE (\%) for the full-data fit and LOCO evaluation.}\label{tab:3}
\end{table}

Table~\ref{tab:3} evaluates the sensitivity of the DRM to the sheltering angle $\theta{}$, upper cumulative-drag quantile $\eta{}$, and coupling rule by varying each setting individually from the baseline configuration $(\eta{} = 0.95, \theta{} = 10^{\circ}$, geometric mean).

Results show that the prediction accuracy is relatively insensitive to the sheltering angle, with $\theta=5^\circ$ and $15^\circ$ yielding LOCO MREs of 29.1\% and 29.3\%, respectively, compared with 29.1\% at the baseline. Varying $\eta$ to 0.90 or 0.99 increases the LOCO MRE to 30.2\% and 31.3\%, while replacing the geometric mean with the arithmetic or harmonic mean gives 33.2\% and 30.3\%, respectively. The much larger errors at $\eta=1.00$ (53.4\% and 58.0\% for the full-data fit and LOCO, respectively) correspond to a limiting geometric-height formulation, $k_M=h_{\mathrm{max}}-d_M$, which departs from the defining drag-distribution-based reference-height construction of the DRM. This marked increase highlights the importance of characterising the effective vertical extent of pressure drag rather than relying on the maximum surface elevation. Excluding this structural limit, the predictions remain relatively stable across the tested range, supporting the robustness of the adopted DRM formulation.

\subsection{Comparison with existing roughness models}

The DRM is benchmarked against four existing roughness models representing different approaches to roughness prediction: the empirical correlations of \citet{Z7HEXBP9M} and \citet{ZZPCZZWWI}, the physics-based wind-shade model of \citet{ZCWG9IM7P}, and the ensemble neural network (ENN) of \citet{ZZLZXKXR5}. Three of these were developed for irregular roughness: the \citet{Z7HEXBP9M} correlation for grit-blasted surfaces with varied skewness, the \citet{ZZPCZZWWI} correlation for randomly distributed roughness elements, and the ENN for pseudo-random surfaces characterised by their height distribution and power spectrum. Only the wind-shade model has previously been applied to regular elements such as cubes and truncated cones. Applying these models to cubes, ribs and periodic waves (classes~A--E) is therefore an extrapolation, and their errors for these classes measure transferability. For this reason, each model is evaluated twice: in its published configuration, and recalibrated or retrained under the same LOCO protocol as the DRM, which removes differences in calibration data from the comparison.

The \citet{Z7HEXBP9M} correlation relates the roughness ratio to height skewness:

\begin{equation}
{k_s} = {k_{{\text{rms}}}}\left\{ {\begin{array}{*{20}{c}}   {2.48{{\left[ {1 + \min \left( {1.5,{S_k}} \right)} \right]}^{2.24}}} \\    {2.11} \\    {2.73{{\left[ {2 + \max \left( { - 0.7,{S_k}} \right)} \right]}^{ - 0.45}}}  \end{array}{\text{    }}\begin{array}{*{20}{c}}   {{S_k} > 0} \\    {{S_k} = 0} \\    {{S_k} < 0}  \end{array}} \right.,
\label{eq:3.4}
\end{equation}
whereas the \citet{ZZPCZZWWI} correlation additionally incorporates effective slope and peak-to-trough height:

\begin{equation}
{k_s} = 1.07\,{k_t}\left[ {1 - \exp \left( { - 3.5E{S_x}} \right)} \right]\left( {0.67S_k^2 + 0.93{S_k} + 1.3} \right),
\label{eq:3.5}
\end{equation}
where the first correlation includes clipping of the skewness $S_{k}$ into the domain of validity of the fit, following \citet{ZCWG9IM7P}; $k_{t} = \max (h) -  \min (h)$. These correlations compress the surface directly into global geometric statistics (with their recalibration forms given in Appendix~\ref{app:comparison}), while wind-shade provides a mechanistic geometry-to-drag mapping by accounting for local surface orientation and upstream sheltering, and the ENN learns a nonlinear mapping from height-distribution and spectral descriptors to $k_{s}$. The comparison results are shown in table~\ref{tab:4}, with supplementary details provided in Appendix~\ref{app:comparison}.

\begin{table}
\centering
\begin{tabular}{@{}l rrrr rrrr@{}}
\toprule
 & \multicolumn{4}{c}{Published configuration$^{a}$}
 & \multicolumn{4}{c}{LOCO} \\
\cmidrule(lr){2-5}\cmidrule(l){6-9}
Model & MRE (\%) & RMSE & RMSLE & $R^{2}$
      & MRE (\%) & RMSE & RMSLE & $R^{2}$ \\
\midrule
DRM (present)              & 27.6 & 2.5  & 0.32 & $0.48$  & \textbf{29.1} & \textbf{2.6} & \textbf{0.34} & $\mathbf{0.40}$ \\
\citet{Z7HEXBP9M}               & 81.3 & 7.1  & 0.89 & $-3.30$ & 43.1 & 3.9 & 0.61 & $-0.28$ \\
\citet{ZZPCZZWWI}            & 97.1 & 10.5 & 0.82 & $-8.41$ & 67.2 & 5.6 & 0.70 & $-1.65$ \\
Wind-shade \citep{ZCWG9IM7P} & 48.5 & 4.7 & 0.59 & $-0.92$ & 53.9 & 5.5 & 0.62 & $-1.58$ \\
ENN \citep{ZZLZXKXR5}      & 64.3 & 5.6  & N/A  & $-1.67$ & 48.5 & 4.1 & N/A  & $-0.45$ \\
\bottomrule
\end{tabular}
\caption{Class-balanced prediction metrics for the DRM and four existing
models on the 260-case database. Bold marks the best LOCO value. RMSLE is not defined for the ENN predictions because some predicted values are negative.
Values are point estimates; the bootstrap means in tables~\ref{tab:bootstrap_full-data} and~\ref{tab:bootstrap_loco} can differ slightly in the last digit.\newline $^{a}$For the DRM, the full-data fit.}\label{tab:4}
\end{table}

With their published configurations (figure~\ref{fig:7}, tables~\ref{tab:4} and~\ref{tab:bootstrap_full-data}), all four existing models show large errors on the present heterogeneous database, with class-balanced MRE between 48.5\% and 97.1\%, approaching or exceeding the LOCO MRE of 56.1\% obtained by predicting the mean value for every case (\S\ref{sec:performance}). The wind-shade model transfers best, followed by the ENN, whereas the two empirical correlations, calibrated on narrower morphology ranges, perform worst. The bootstrap results further confirm this overall pattern, with the 95\% CIs for wind-shade (41.6--56.2\%) and ENN (55.2--74.2\%) spanning the mean-prediction baseline, while both empirical correlations (Flack: 70.9--93.1\%; Forooghi: 78.5--115.8\%) remain clearly above it.

Figure~\ref{fig:8}(\textit{a}--\textit{d}), tables~\ref{tab:4} and~\ref{tab:bootstrap_loco} show the corresponding results under LOCO, with each model recalibrated on six classes and evaluated on the excluded class. Recalibration roughly halves the MRE of the Flack correlation, which becomes the most accurate of the four (43.1\%), and also improves the Forooghi correlation and the ENN, but not wind-shade, whose MRE rises from 48.5\% to 53.9\%. All four models retain negative class-balanced $R^{2}$, with their bootstrap 95\% CIs remaining entirely below zero, indicating that their geometry-to-roughness relationships remain sensitive to surface morphology. Only the recalibrated Flack correlation improves clearly on the mean-value prediction, whereas the ENN performs comparably to it.

The class-wise LOCO errors in figure~\ref{fig:8}(\textit{e}) show where each model fails. The Flack correlation and wind-shade are least accurate for cubes and cuboids (class~A), the Forooghi correlation for real-origin surfaces (class~G), and the ENN shows elevated errors for class~G and several other excluded classes. The DRM gives the lowest MRE in five of the seven classes, an aggregate MRE 14--38 percentage points below the four existing models, and the only positive class-balanced $R^{2}$.

\subsection{Contribution of retained physical information}\label{sec:ablation}

\begin{figure}[htbp]
\centering
\includegraphics[width=\linewidth,height=0.80\textheight,keepaspectratio]{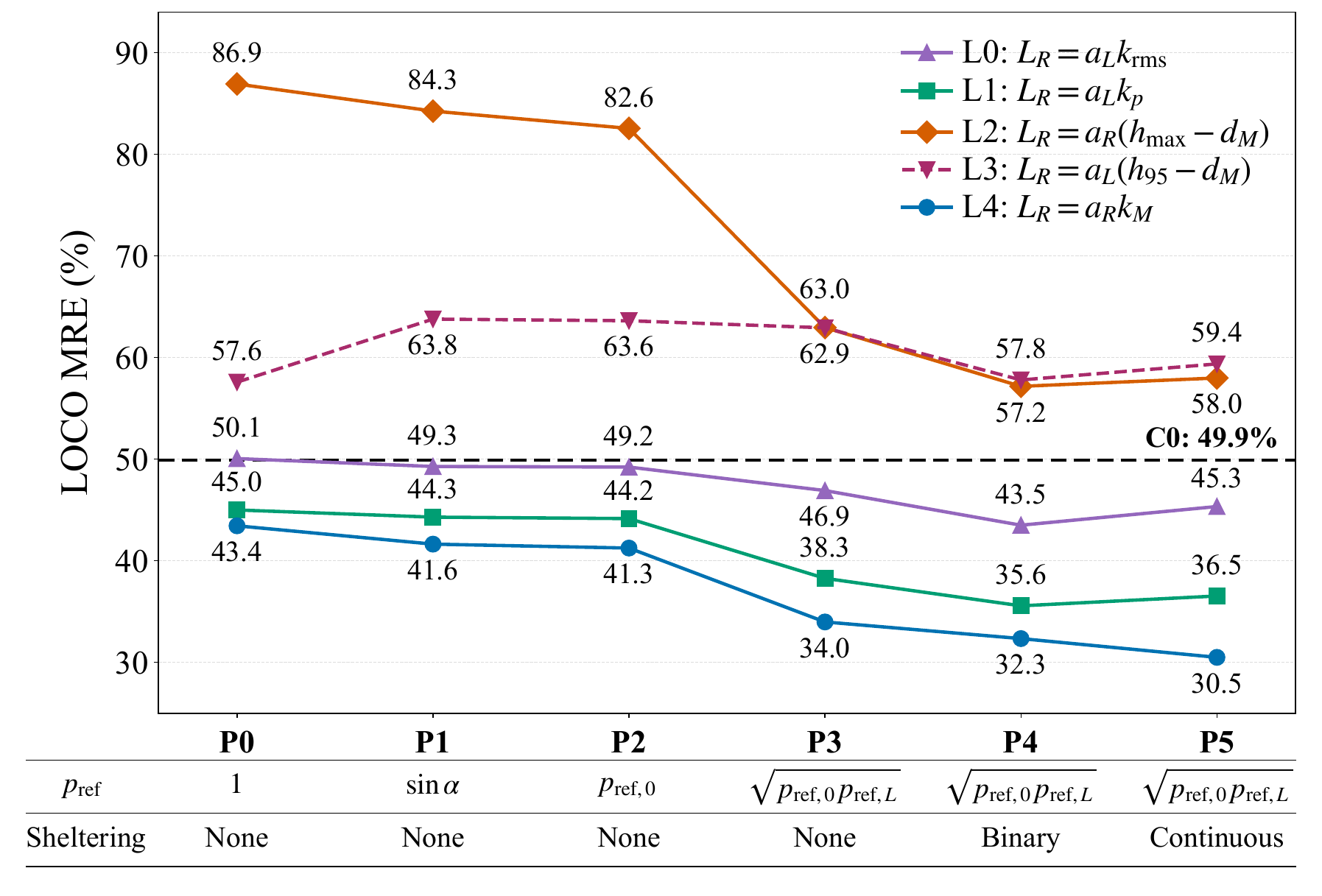}
\caption{Controlled ablation of the local pressure response function (P0--P5) and reference height (L0--L4) in the DRM. All configurations are evaluated on a common subset of 246 cases, excluding 11 sharply stepped cases for which binary sheltering causes both L2 and L4 at P4 to vanish and 3 sparse surfaces causing L3 to be negative. The dashed horizontal line denotes the mean-prediction baseline (C0).}\label{fig:9}
\end{figure}

Figure~\ref{fig:9} examines the individual and coupled effects of the reference-velocity and reference-height closures through a two-dimensional ablation of the local pressure response function (P0--P5) and the reference height definition (L0--L4). The pressure hierarchy starts from a constant pressure response (P0, $p_{\mathrm{ref}} = 1$), successively incorporating local inclination (P1, $p_{\mathrm{ref}} = \sin \alpha{}$), flow-relative surface orientation (P2, $p_{\mathrm{ref}} = p_{\mathrm{ref},0}$), and the height-autocorrelation-scale correction (P3, ${p_{\mathrm{ref}}} = \sqrt {{p_{\mathrm{ref},0}}{p_{\mathrm{ref},L}}}$), followed by binary (P4) or continuous (P5) upstream sheltering.

Each pressure closure is combined with five definitions of the reference height $L_R$: $a_{L} k_{\mathrm{rms}}$ (L0), $a_{L} k_{p}$ (L1), $a_{R} (h_{\mathrm{max}} -  d_{M})$ (L2), $a_{L} (h_{\mathrm{95}} -  d_{M})$ (L3), and $a_{R} k_{M}$ (L4), where $h_{95}$ is the 95th-percentile height of the surface-height distribution, satisfying $\int_{h_{\min}}^{h_{95}} f_h(z)\,\mathrm{d}z = 0.95$, and $a_{L}$ is a fitted length coefficient analogous to $a_{R}$, preserving the same number of calibrated parameters. L0 and L1 employ geometric height statistics, whereas L2 subtracts the modelled drag centroid from the geometric maximum, as widely employed in previous studies \citep{ZAMU97F24,ZKMDIYNPZ,Z6ABN5N9Q,ZVSH2T7VM}. L3 further utilises $h_{95}$ as a robust, geometric-height-based upper elevation of the reference height, while L4 employs the drag-distribution scale $k_{M}$ introduced here, relating $L_{R}$ directly to the modelled vertical extent of drag-carrying roughness. 

All configurations are evaluated on a common subset of 246 surface cases. Fourteen cases are excluded for two reasons. First, eleven sharply stepped surfaces (seven cube and cuboid surfaces from class A \citep{Z52TSV429,ZCY6NBEPK,ZCPVF5XSN,ZDDDZDP5T} and four transverse-rib surfaces from class D \citep{ZPTND2QK4,ZPF588BG2,ZK7IK7XXE}) cause both L2 and L4 at P4 to vanish because binary sheltering concentrates the modelled drag at the maximum surface elevation. Second, three sparse surfaces (one cube surface of class A \citep{ZCPVF5XSN} and two transverse-rib surfaces of class D \citep{ZPTND2QK4}) have roughness elements occupying less than 5\% of the projected area, resulting in a negative L3.

Figure~\ref{fig:9} first provides quantitative evidence of the limitations associated with the geometric-height-based reference-height formulation. L2 or L3 consistently produces the largest LOCO errors, with the MRE ranging from 57.2\% to 86.9\% and remaining above the mean-prediction baseline throughout (C0 = 49.9\%, the LOCO MRE of the mean-value prediction on this 246-case subset). The geometric 95th-percentile formulation L3 also remains above the baseline, with MREs of 57.6--63.8\%. In contrast, the drag-distribution-based L4 achieves the lowest MRE at every pressure level, decreasing from 43.4\% at P0 to 30.5\% at P5. Figure~\ref{fig:C3} provides a morphological explanation for this limitation. The ratio $(h_{\mathrm{max}} -  d_{M})/(H_{M} -  d_{M})$ remains close to unity for relatively regular cuboidal surfaces (class A) but varies substantially across more complex morphologies, reaching the maximum (8.74) in real-origin surfaces (class G). Although using the geometric 95th-percentile height reduces the influence of isolated high peaks, the corresponding ratio $(h_{95}-d_M)/(H_M-d_M)$ also exhibits morphology-dependent deviations from unity, particularly for synthetic random surfaces (class F). This variation indicates that geometry-based upper elevations can differ substantially from the effective upper elevation of drag action, introducing morphology-dependent discrepancies that are difficult to accommodate with globally calibrated coefficients.

The ablation result in figure~\ref{fig:9} also reveals that the predictive gains from refining the local pressure response depend on the reference-height closure and are enhanced when the wall-normal drag distribution is retained. While L0--L3 show no further improvement from P4 to P5, L4 continues to improve. Moreover, the advantage of L4 over L0 increases from 6.7 percentage points at P0 to 14.8 percentage points at P5, and that over L1 increases from 1.6 to 6.0 percentage points (at P5, 30.5\% for L4 compared with 36.5\% for L1).

Additionally, the L4 sequence clarifies the contributions of individual pressure-response components. Introducing surface inclination reduces the MRE from 43.4\% at P0 to 41.6\% at P1, while accounting for flow-relative orientation provides a further reduction to 41.3\% at P2. The height-autocorrelation-scale correction provides the largest individual improvement (7.3 percentage points), highlighting the predictive value of spatially persistent morphological features alongside the local surface orientation. Introducing binary sheltering at P4 provides a modest further reduction to 32.3\%, whereas continuous sheltering at P5 yields 30.5\%, a difference comparable to the sampling uncertainty of the class-balanced MRE (\S\ref{sec:performance}). Continuous sheltering also eliminates the zero-reference-height degeneracy encountered with binary sheltering for the 11 sharply stepped surfaces, thereby extending the applicability of the model. The paired-bootstrap results (table~\ref{tab:L4_paired_bootstrap}) further show that all five successive refinements yield positive MRE reductions in 74--100\% of the bootstrap replicates. Although some individual gains remain subject to sampling uncertainty, their combined effect is robust: P0--P5 reduces the MRE by 12.9 percentage points (95\% CI: 8.9--17.5), with positive reductions in all $10^4$ replicates.

\FloatBarrier
\section{Discussion}\label{sec:discussion}

\subsection{Assessment of the modelled pressure-drag distribution}\label{sec:drag-assessment}

The physical consistency of the pressure-drag distribution modelled by DRM is assessed through comparisons with DNS-resolved drag distributions for the grit-blasted roughness of \citet{ZDYFKIKK6}, using the DNS of \citet{ZM6EFQEKA} at friction Reynolds number $Re_{\tau}=u_\tau\delta/\nu=540$, and independently reported drag-centroid heights across different roughness morphologies from previous studies \citep{ZCY6NBEPK,ZM6EFQEKA,Z7FUQVURC,ZZLZXKXR5}, with wind-shade serving as a physics-based benchmark throughout.

\begin{figure}[htbp]
\centering
\includegraphics[width=\linewidth,height=1.00\textheight,keepaspectratio]{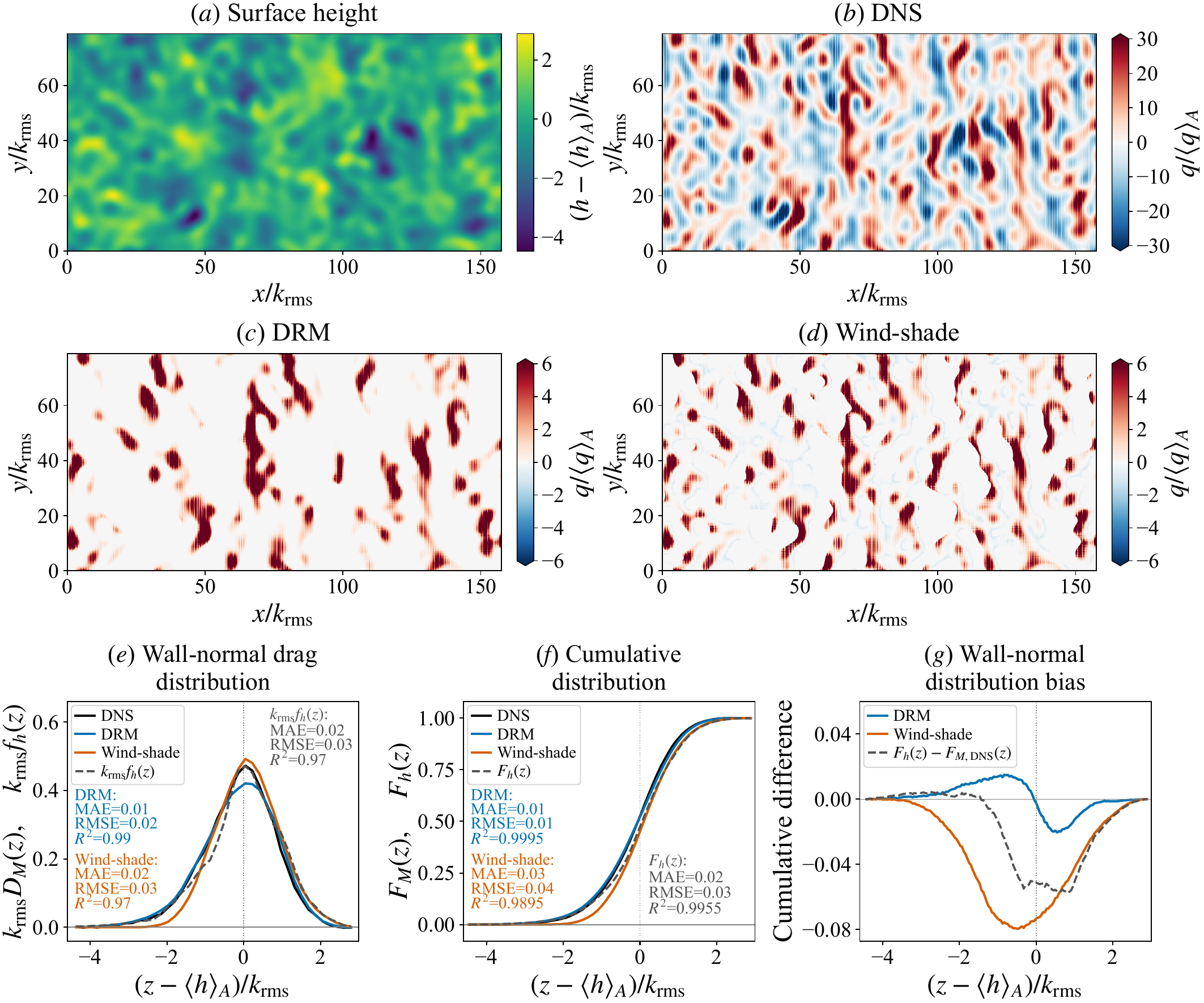}
\caption{Comparison of the streamwise pressure-drag fields and their wall-normal distributions predicted by DRM and wind-shade against DNS for the grit-blasted roughness case of \citet{ZM6EFQEKA} at $Re_{\tau{}} = 540$, based on the surface of \citet{ZDYFKIKK6}. $(a)$ Normalised surface height; (\textit{b}--\textit{d}) streamwise pressure-drag fields $q(x,y)$ from DNS, DRM, and wind-shade, respectively. The DNS pressure field is first shifted to set its minimum to zero, providing a reference for evaluating the signed local pressure drag, which is then averaged at corresponding locations given the geometrically identical upper and lower walls. In (\textit{b}--\textit{d}), each field is normalised by its area-averaged value. $(e)$ Wall-normal pressure-drag distributions $D_{M}(z)$ from DNS, DRM and wind-shade; $(f)$ corresponding cumulative distributions $F_M(z)$; $(g)$ deviations of the modelled cumulative drag distributions from DNS ($F_M(z)-F_{M,\mathrm{DNS}}(z)$). As a geometric reference, the grey dashed lines in panels (\textit{e}--\textit{g}) show, respectively, the dimensionless surface-height probability density $k_{\mathrm{rms}}f_h(z)$, the cumulative height distribution $F_h(z)=\int_{h_{\min}}^{z} f_h(\zeta)\,\mathrm{d}\zeta$, and the difference $F_h(z) - F_{M,\mathrm{DNS}}(z)$ between the projected-area fraction and the DNS pressure-drag fraction below $z$.}\label{fig:10}
\end{figure}

As shown in figure~\ref{fig:10}, the DNS-resolved streamwise pressure drag field (figure~\ref{fig:10}$(b)$) exhibits substantial positive and negative contributions, whereas DRM and wind-shade (figures~\ref{fig:10}$(c)$ and $(d)$) primarily reproduce the dominant positive-drag regions around exposed roughness features. With the minimum DNS pressure shifted to zero, the sign of the local pressure drag follows the streamwise surface slope, while the pronounced negative contributions on negative slopes may be associated with wake recovery, which neither model explicitly captures. DRM excludes negative-slope contributions, while wind-shade largely suppresses them through its binary sheltering treatment. Consequently, both models fail to reproduce the negative pressure drag observed in DNS, as further illustrated by the streamwise profiles in Appendix~\ref{app:profiles} (figure~\ref{fig:D1}). Quantitatively, DRM achieves a spatial correlation coefficient of $r = 0.67$ and a coefficient of determination of $R^{2}=0.27$, compared with $r = 0.68$ and $R^{2}=0.27$ for wind-shade. The two models thus exhibit comparable pointwise agreement with DNS, although substantial local discrepancies remain in both predictions.

In contrast, the wall-normal drag distributions show closer agreement with DNS. As shown in figure~\ref{fig:10}$(e)$, both models reproduce the principal peak of $D_M(z)$ near the mean surface elevation, although they differ in how drag is distributed across elevations. Wind-shade reproduces the peak magnitude more closely but underrepresents drag at lower elevations, whereas DRM predicts a broader distribution that more closely follows the overall DNS profile. For the dimensionless distribution $k_{\mathrm{rms}}D_M(z)$, the DRM achieves a mean absolute error (MAE) of 0.01, RMSE of 0.02 and $R^2=0.99$, outperforming wind-shade (0.02, 0.03 and 0.97, respectively). The geometric height distribution yields the same metrics as wind-shade, so that wind-shade offers no improvement over this simple geometric baseline.

The cumulative pressure-drag distributions (figure~\ref{fig:10}$(f)$) show the same ranking. DRM closely follows the DNS profile, with MAE and RMSE both equal to 0.01 and $R^2=0.9995$, compared with 0.03, 0.04 and 0.9895 for wind-shade, respectively. Notably, the geometric-height baseline already achieves $R^2=0.9955$, whereas wind-shade performs worse in all three metrics and DRM improves upon both.

The corresponding deviations in figure~\ref{fig:10}$(g)$ further reveal that the cumulative-distribution bias remains within approximately 0.02 for DRM, whereas wind-shade systematically underestimates the cumulative drag over most of the elevation range, with a maximum negative deviation approaching 0.08. By comparison, the DNS cumulative drag exceeds the geometric height fraction by up to approximately 0.06 across the central roughness layer. Because cumulative distributions increase monotonically from zero to unity, high $R^2$ values for $F_M$ are expected for any plausible model, and the differences in $D_M$ and in the cumulative bias are more discriminating. With this caveat, and noting that the comparison is restricted to a single surface, these results indicate that DRM captures the wall-normal organisation of pressure drag closely despite its moderate pointwise correspondence with DNS. The agreement in $D_M(z)$ and $F_M(z)$ with DNS supports the construction of the drag centroid $d_M$ and cumulative-drag height $H_M$, which together determine the reference height $L_R$. The results also suggest that the principal vertical characteristics of pressure drag can be approximated accurately without reproducing its full spatial complexity.

\begin{figure}[htbp]
\centering
\includegraphics[width=\linewidth,height=0.70\textheight,keepaspectratio]{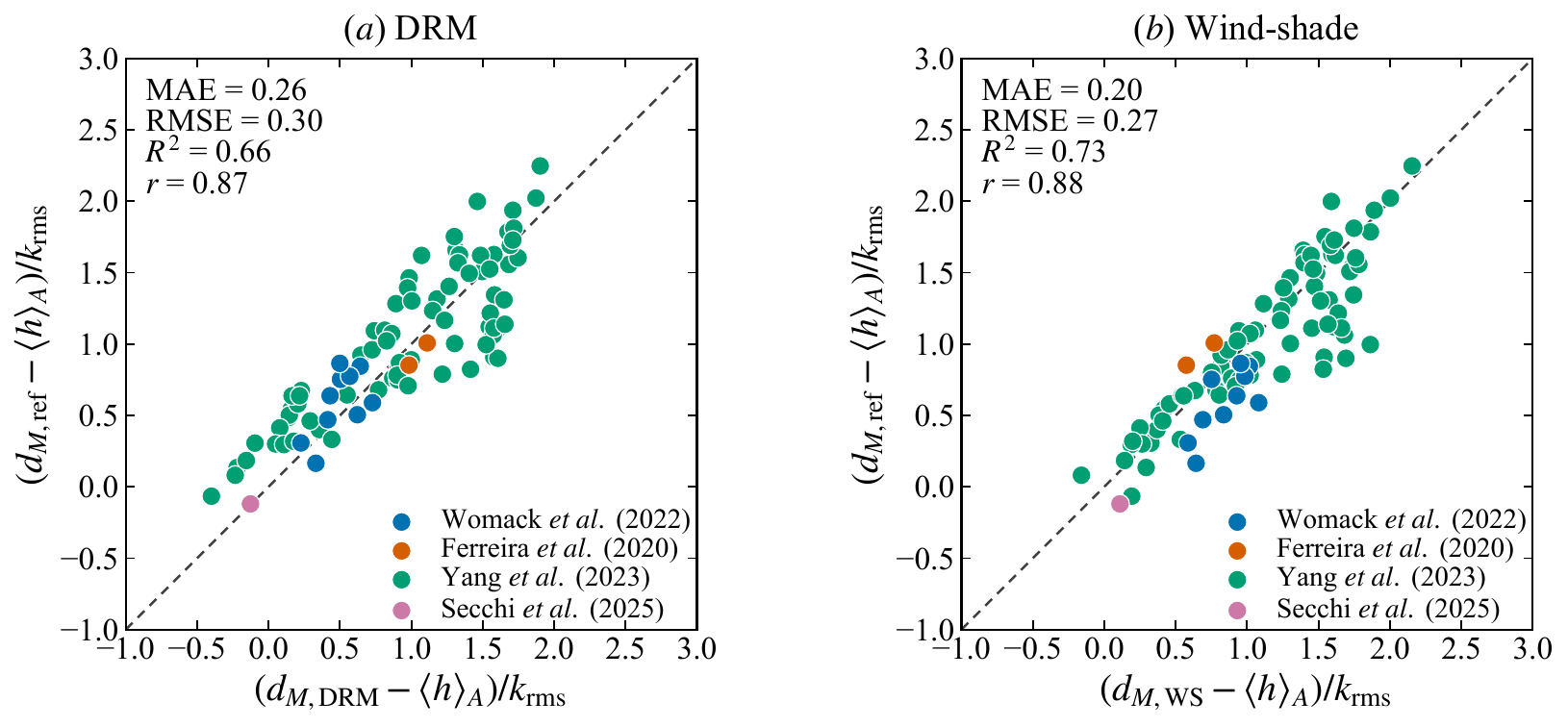}
\caption{Comparison of modelled and reported drag centroids: $(a)$ DRM $(d_{M,\mathrm{DRM}})$; $(b)$ wind-shade $(d_{M,\mathrm{WS}})$. $d_{M,\mathrm{ref}}$ denotes the reported drag centroid. Dashed lines indicate equality. MAE means the mean absolute error. The cases from \citet{Z7FUQVURC} are restricted to plan-area density $\lambda{}_{p} \geq  0.4$, following the authors’ observation that $d$ becomes less reliable at lower $\lambda{}_{p}$.}\label{fig:11}
\end{figure}

Figure~\ref{fig:11} further compares the predicted drag centroid $d_M$ with independently determined reference values across several roughness morphologies. These include truncated cones from \citet{Z7FUQVURC}, with the reference drag-centroid height inferred from the zero-plane displacement through mean velocity profiles; cuboidal elements from \citet{ZCY6NBEPK} and grit-blasted roughness from \citet{ZM6EFQEKA}, with reference heights obtained directly from pressure-drag distributions; and irregular surfaces from \citet{ZZLZXKXR5}, with reference heights obtained from total-drag distributions (pressure plus viscous drag). The inclusion of viscous drag is expected to have little effect on the centroid height in the fully rough regime, where pressure drag dominates.

\begin{table}
\centering
\scriptsize\setlength{\tabcolsep}{1pt}\renewcommand{\arraystretch}{1.12}
\begin{tabular}{@{}>{\centering\arraybackslash}m{0.26\linewidth}>{\centering\arraybackslash}m{0.12\linewidth}>{\centering\arraybackslash}m{0.28\linewidth}>{\centering\arraybackslash}m{0.12\linewidth}>{\centering\arraybackslash}m{0.13\linewidth}@{}}
\toprule
 & Number of cases & Surface morphology & DRM MAE & Wind-shade MAE \\
\midrule
\citet{Z7FUQVURC} & 10 & truncated cone (class B) & 0.18 & 0.26 \\
\citet{ZCY6NBEPK} & 2 & cuboidal element (class A) & 0.12 & 0.26 \\
\citet{ZZLZXKXR5} & 78 & irregular surface (class F) & 0.27 & 0.19 \\
\citet{ZM6EFQEKA} & 1 & grit-blasted roughness (class G) & 0.01 & 0.23 \\
Total & 91 & — & 0.26 & 0.20 \\
\bottomrule
\end{tabular}
\caption{Morphology-specific MAE of the drag-centroid predictions shown in figure~\ref{fig:11}.}\label{tab:5}
\end{table}

Both models reproduce the overall variation in drag-centroid height across these surface families. Over all 91 cases, wind-shade gives lower errors than the DRM, with an MAE of 0.20, RMSE of 0.27 and $R^2=0.73$, compared with 0.26, 0.30 and 0.66 for the DRM. This aggregate is dominated by the irregular surfaces of \citet{ZZLZXKXR5}, which constitute 78 of the 91 cases and for which wind-shade is more accurate, whereas the DRM yields smaller errors for the remaining three morphologies (table~\ref{tab:5}). Weighting the four morphology groups equally reverses the ranking (MAE of 0.14 versus 0.23, RMSE of 0.20 versus 0.26 and $R^2$ of 0.87 versus 0.76), but this reversal relies on groups containing fewer cases and should therefore be regarded as indicative only. Overall, the two models approximate the drag-centroid height with comparable accuracy, with morphology-dependent differences that may reflect their distinct representations of local pressure response and upstream sheltering.

Taken together, the DNS comparison and the cross-morphology centroid assessment provide complementary, albeit limited, evidence for the drag-distribution-based reference height. The DNS results indicate that, for the surface examined, DRM reproduces the principal vertical characteristics of pressure drag despite discrepancies in its local spatial distribution, while the centroid comparison indicates that it approximates the effective elevation of drag action across different surface morphologies with an accuracy comparable to that of wind-shade. These results are consistent with the DRM reference-height formulation, although DNS-resolved drag distributions for further surfaces are required for a more stringent test.

\subsection{Mechanistic consistency of morphology-dependent roughness responses}
\label{sec:mechanistic-consistency}

\begin{figure}[htbp]
\centering
\includegraphics[width=\linewidth,height=1.00\textheight,keepaspectratio]{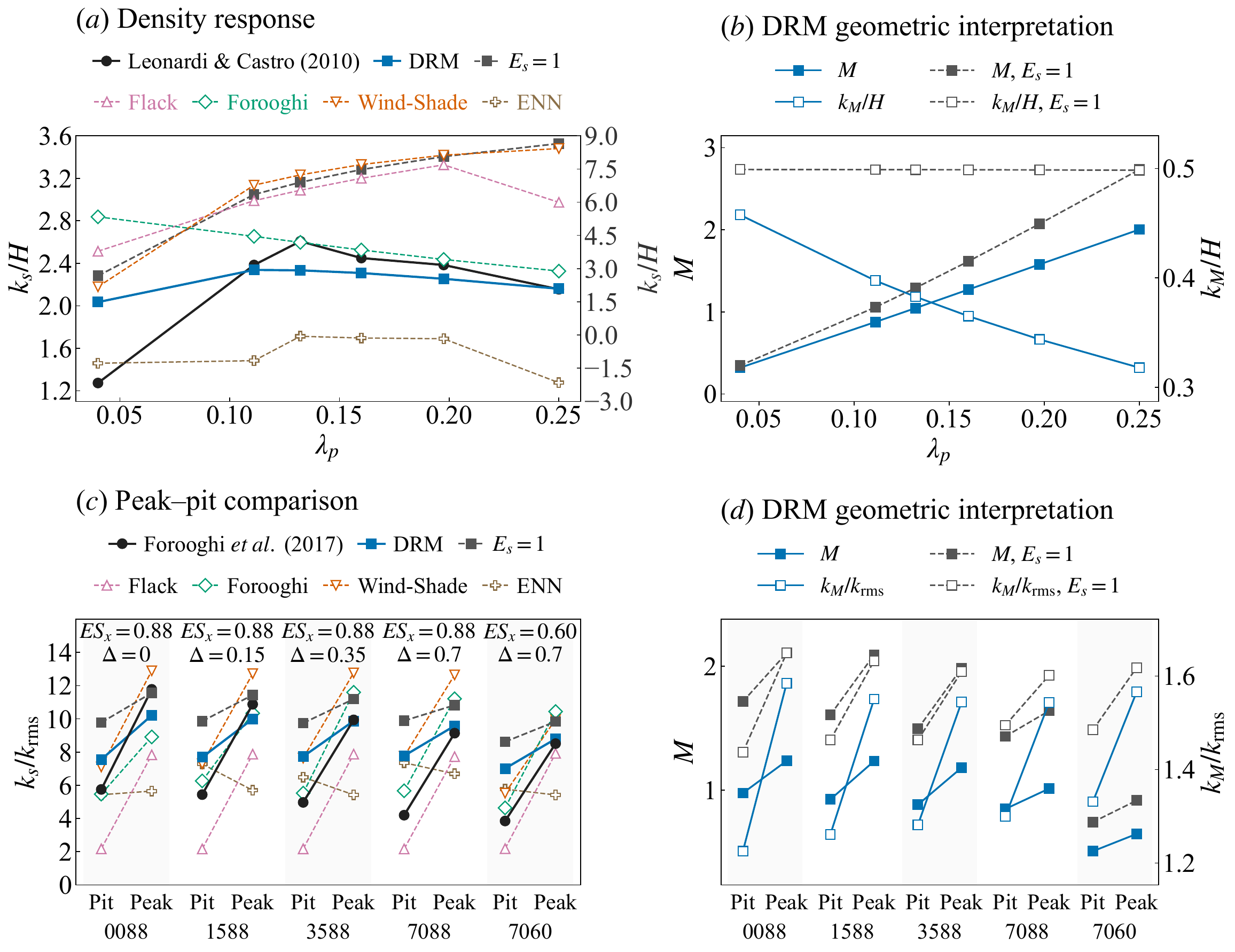}
\caption{Roughness responses to element density and peak–pit asymmetry: comparison of the DRM with reference data and existing models. $(a)$ $k_{s}/H$ versus plan-area density $\lambda{}_{p}$ for the staggered arrays of equal-height cubes from \citet{ZCPVF5XSN}, where $H$ is the cube height. The reference data, DRM and its unsheltered variant $(E_{s} = 1)$ use the left ordinate, while the four existing models use the right ordinate. $(b)$ Corresponding integrated drag magnitude $M$ (left ordinate) and vertical drag-distribution length $k_{M}/H$ (right ordinate). $(c)$ Predictions of $k_{s}/k_{\mathrm{rms}}$  for five statistically matched pairs of pit-dominated and peak-dominated surfaces from \citet{ZZPCZZWWI}. Each pair has comparable kurtosis $K_{u}$ and matched $k_{\mathrm{rms}}$, effective slope $ES_x$ and peak-height distribution parameter $\rmDelta{}$, defined as $\rmDelta{}= 2.33\sigma{}_{p}/k_{pe}$, where $\sigma{}_{p}$ and $k_{pe}$ are the standard deviation and mean of roughness-element peak heights, respectively. $(d)$ Corresponding DRM values of $M$ and $k_{M}/k_{\mathrm{rms}}$. The four existing models use their published configurations. For $(a)$ and $(b)$, the DRM is calibrated excluding the six \citet{ZCPVF5XSN} cases; for $(c)$ and $(d)$, it is calibrated excluding the ten \citet{ZZPCZZWWI} cases.}\label{fig:12}
\end{figure}

Figure~\ref{fig:12} examines two established morphology-dependent roughness responses: the non-monotonic dependence of $k_{s}$ on plan-area density $\lambda{}_{p}$ and the greater roughness of peak-dominated than pit-dominated surfaces. These comparisons test whether the DRM captures how mutual sheltering and height asymmetry influence both the magnitude and wall-normal distribution of pressure drag.
Because $k_s$ depends on both the integrated drag magnitude $M$ and the drag-distribution scale $k_M$, the two pathways need not act in the same direction. A morphological change that increases $M$ can simultaneously contract the wall-normal extent of the drag, so that the reduction in reference height offsets or even outweighs the effect of the increased drag on $k_s$.

For the staggered cube arrays of \citet{ZCPVF5XSN}, the reference $k_{s}/H$ initially increases with plan-area density $\lambda{}_{p}$, reaches a maximum and subsequently declines as mutual sheltering becomes stronger (figure~\ref{fig:12}$(a)$). The DRM captures this non-monotonic response, with relative errors of 16\% and 10\% in the peak location and magnitude, respectively. However, its variation with $\lambda_p$ is considerably weaker than in the reference data, and the sparsest array ($\lambda_p = 0.04$) is overpredicted by approximately 60\%. In contrast, the Forooghi correlation decreases monotonically, the ENN yields non-physical negative values, and wind-shade increases monotonically. The Forooghi correlation and ENN rely on fitted relationships without explicitly accounting for the underlying sheltering and drag-redistribution mechanisms, limiting their ability to capture the observed trend and highlighting the importance of incorporating physical mechanisms into empirical and data-driven models. The Flack correlation also exhibits a maximum, but substantially overpredicts its magnitude (195\% relative error) and misplaces its location (49\% relative error). This turnover arises from the interplay between increasing $k_{\mathrm{rms}}$ and the imposed skewness cap, rather than an explicit representation of mutual sheltering.

The monotonic response of wind-shade is particularly instructive because the model explicitly accounts for upstream sheltering. Within the examined $\lambda{}_{p}$ range, the increase in windward drag outweighs its sheltering-induced attenuation, while the geometry-based reference height $k_{p}$ changes insufficiently to reverse the increasing drag response. This contrast suggests that representing sheltering alone is insufficient without an appropriate reference-height closure that captures the vertical distribution of local drag.

In the DRM, the declining branch arises from a sheltering-induced contraction of the drag-carrying height. As shown in figure~\ref{fig:12}$(b)$, across all six cube arrays, $H_{M}/H$ remains nearly constant at 0.997, while $d_{M}/H$ increases from 0.54 to 0.68, reducing $k_{M}/H$ from 0.46 to 0.32. This upward shift is consistent with the DNS observations of \citet{ZCPVF5XSN}, who reported an increasing concentration of pressure drag toward the cube crest as $\lambda{}_{p}$ increased. Consequently, the reduction in $k_{M}$ competes with the increase in integrated drag magnitude $M$. Between $\lambda{}_{p} = 0.11$ and 0.25, the 20.0\% reduction in $k_{M}/H$ outweighs the 15.6\% increase in the exponential term associated with $M$, yielding a 7.6\% decline in $k_{s}/H$. Without sheltering, $k_{M}/H$ remains nearly constant, so that $k_s/H$ increases monotonically from 2.28 to 3.53 over the full $\lambda{}_{p}$ range. These results highlight the importance of incorporating the wall-normal distribution of drag into the reference-height closure.

The five matched peak–pit pairs of \citet{ZZPCZZWWI} provide a complementary test of height asymmetry. As shown in figure~\ref{fig:12}$(c)$, the reference DNS results show that peak-dominated surfaces produce approximately twice the roughness of their pit-dominated counterparts. The Flack and Forooghi correlations and wind-shade also reproduce this ordering, whereas the ENN captures it for only one of the five pairs. The DRM correctly predicts the ordering for all five pairs, although it underestimates the contrast, primarily because of overpredicted roughness for pit-dominated surfaces. As shown in figure~\ref{fig:12}$(d)$, both $M$ and $k_{M}/k_{\mathrm{rms}}$ are greater for peak-dominated surfaces, indicating that the roughness contrast arises from differences in both drag magnitude and its vertical extent. Removing sheltering preserves the peak–pit contrast but substantially increases the overprediction of pit-dominated roughness, indicating that differences in local pressure response and wall-normal drag distribution contribute to the contrast independently of sheltering; accounting for sheltering further amplifies the contrast and improves agreement with the DNS results.

This interpretation is consistent with the DNS findings of \citet{Z8V7Y25VR} and \citet{ZVCC3JQCE}, who showed that protruding peaks experience substantial pressure differences on their exposed windward faces, whereas the flow tends to skim over recessed pits, concentrating pressure drag around their surrounding features. The DRM captures these differences through its local pressure response, sheltering, and resulting drag distribution, reproducing the observed peak–pit ordering without an explicit skewness correction.

Together, the density and peak–pit comparisons demonstrate how the DRM translates morphology-dependent changes in pressure-drag magnitude and vertical organisation into distinct roughness responses. In particular, the density-dependent upward shift of the drag centroid is consistent with DNS observations and provides a mechanistic basis for the non-monotonic roughness response. These results support the physical consistency of the drag-distribution-based reference-height formulation beyond predictive accuracy alone, and the contrasting behaviour of the benchmark models further illustrates the value of incorporating and testing physical constraints in transferable roughness models.

\subsection{Implications, limitations and future directions}\label{sec:implications}

The present results suggest that the predictive benefits of resolving local surface–flow interactions depend not only on the level of detail in the local pressure-drag representation but also on how the resulting drag information is retained in macroscopic roughness closures. The DRM addresses this by deriving both the reference velocity and the reference height from a common pressure-drag field. Nevertheless, the DRM remains a reduced-order model for fully rough flows, with simplified treatments of spatially varying incident velocity and leeward pressure recovery.

These simplifications are particularly relevant to strongly organised roughness, for which collective separated-flow dynamics can substantially influence pressure drag. Figure~\ref{fig:6} shows the largest relative errors for periodic waves and the largest RMSE for transverse ribs. For ribbed surfaces, element spacing governs cavity recirculation, shear-layer development and reattachment \citep{Z6Y9BYJ4E,ZFFUBVA9F}, while wave geometry influences flow separation and surface-pressure distributions \citep{Z5BZIF2AL}. Such flow interactions redistribute pressure drag among neighbouring roughness features but are not explicitly resolved by the present geometric closures, potentially contributing to the observed morphology-dependent deviations.

The current formulation is also restricted to the fully rough regime. In transitionally rough flows, the contributions of viscous and pressure stresses vary with Reynolds number, requiring an additional description of their interaction. Introducing a viscous-stress closure, following the approach explored by \citet{ZCWG9IM7P}, could offer a potential extension across roughness regimes.

The database of 260 cases enables systematic assessment of cross-morphology transfer through LOCO validation across seven surface classes, but broader validation remains necessary, particularly for real-origin roughness, which accounts for only eight cases. Independent datasets spanning different surface morphologies, flow orientations and topographic resolutions would help establish the model's wider applicability. Flow-informed inverse approaches, such as that of \citet{ZBITY4M85}, may provide complementary constraints from limited flow measurements. Additionally, the present model requires an identifiable autocorrelation scale in each direction along which the surface height varies; alternative treatments for surfaces without such crossings remain to be assessed.

Future improvements may therefore focus on representing separated-flow dynamics and extending the pressure-drag formulation beyond the fully rough regime. The drag-informed quantities developed here may also provide physically meaningful inputs or constraints for data-driven models, offering a route to incorporating surface–flow interaction mechanisms into roughness prediction while improving accuracy and transferability.

\FloatBarrier
\section{Conclusions}\label{sec:conclusions}

A drag-distribution roughness model (DRM) has been developed to predict the equivalent sand-grain roughness $k_s$ from three-dimensional surface topography in the fully rough regime. Its central idea is that both quantities entering the fully rough logarithmic law are obtained from a single modelled pressure-drag field: the integrated drag magnitude sets the reference velocity, and the wall-normal distribution of the same drag sets the reference height, defined as the distance between the drag centroid and the 95\% cumulative-drag height. The drag field accounts for local surface orientation, morphology at the height-autocorrelation scale and continuous upstream sheltering, and the model contains two globally calibrated coefficients.

Across 260 cases in seven morphology classes, the DRM attains a class-balanced mean relative error of 29.1\% under leave-one-class-out cross-validation, compared with 43.1--67.2\% for four existing empirical, physics-based and data-driven models evaluated under the same protocol, and loses little accuracy relative to the full-data fit (27.6\%). The ablation analysis shows that the reference-height closure controls how much of the resolved drag information reaches the prediction: with the drag-based reference height, every refinement of the local pressure response lowers the error and the cumulative gain (12.9 percentage points) is robust, whereas geometric reference heights show no consistent improvement; replacing the geometric reference height of the wind-shade model, $k_p$, by the drag-distribution scale reduces the LOCO error on the 246-case ablation subset from 36.5\% to 30.5\% for the complete pressure-response formulation. Among the individual components, the height-autocorrelation-scale correction contributes most. For a grit-blasted surface, the modelled wall-normal drag distribution agrees closely with DNS although the pointwise drag field agrees moderately, and the modelled drag centroids follow reference values across four morphology types with an accuracy comparable to that of the wind-shade model. The DRM also captures the non-monotonic dependence of $k_s$ on element density, albeit with a weaker variation than observed; in the model, this response results from the competition between increasing integrated drag and a sheltering-induced contraction of the drag-carrying height. It further reproduces the greater roughness of peak-dominated than pit-dominated surfaces, for which both the integrated drag magnitude $M$ and the drag-distribution scale $k_M$ are larger.

The model is restricted to the fully rough regime, represents viscous drag only implicitly through the calibrated coefficients and does not resolve leeward pressure recovery, separation and reattachment, which may contribute to the larger errors for transverse ribs and periodic waves, where organised separation is strongest. The drag-distribution assessment is based on a single DNS surface, and real-origin surfaces are represented by only eight cases, so validation on independent data remains necessary. Extensions to transitionally rough flow and to separated-flow effects are natural next steps. More generally, the results indicate that the wall-normal distribution of pressure drag, and not only its magnitude, carries information needed for transferable roughness prediction.

\textbf{Data availability statement. } Raw data are available from the corresponding author upon reasonable request. A Python implementation of the DRM is available at \url{https://github.com/token233811/Drag-distribution-roughness-model}.

\textbf{Supplementary material. }Supplementary Table S1 (Table\_S1\_DRM\_260\_cases.xlsx) provides the database of 260 roughness cases used in this study, including the reference equivalent sand-grain roughness values, the corresponding roughness Reynolds numbers $k_s^+$ and streamwise effective slope $ES_x$, and the model predictions with the corresponding normalised vertical drag-distribution scale $k_M/k_{\mathrm{rms}}$ and area-averaged dimensionless drag magnitude $M$. Supplementary Note S1 (Literature evidence for fully rough behaviour at ks+ smaller than 70.pdf) presents case-specific evidence from the original literature supporting the classification of the eight cases with $k_s^+<70$ as fully rough.

\textbf{Funding.} 
This work was supported by the Jing-Jin-Ji Regional Integrated Environmental Improvement-National Science and Technology Major Project (2025ZD1202101), Open Research Fund Program of the State Key Laboratory of Hydroscience and Engineering (sklhse-TD-2026-B01), the Sichuan Science and Technology Program (2025ZHCG0016, 2026YFHZ0145), EIRI Innovation and Expansion Project (No. 210042025061), and Organized Research Project of Sichuan Energy Internet Research Institute, Tsinghua University (No. 35130240067). Calculations were supported by the Center of High Performance Computing, Tsinghua University.

\textbf{Acknowledgements.}
The authors thank Francesco Secchi for sharing the data of his body-conforming direct numerical simulations of turbulent channel flow over the grit-blasted surface at $Re_{\tau}=540$ \citep{ZM6EFQEKA}, which enabled the analysis of the pressure distribution on the rough surface in \S\ref{sec:drag-assessment} and Appendix~\ref{app:profiles}. The authors gratefully acknowledge the roughness database \url{https://roughnessdatabase.org/} hosted at the University of Southampton that provides public access to crucially important data in this field. ChatGPT and Codex (OpenAI) were used to assist with language editing and code development, respectively. The authors reviewed and verified the resulting text, code and numerical results and take full responsibility for the scientific content and conclusions of this study.

\textbf{Declaration of interests. }The authors report no conflict of interest.

\FloatBarrier
\appendix
\renewcommand{\theequation}{\thesection\arabic{equation}}
\renewcommand{\theHsection}{appendix.\Alph{section}}
\section{Derivation of the pressure-drag formulation and numerical implementation of the DRM}\label{app:derivation}

\subsection{The streamwise force balance relating the pressure drag to the reference velocity}\label{app:force-balance}

Considering the streamwise component of the pressure force acting on a single-valued rough surface, the outward unit normal and differential surface area are

\begin{equation}
{\boldsymbol{n}} = \frac{{\left( { - {h_x}, - {h_y},1} \right)}}{{\sqrt {h_x^2 + h_y^2 + 1} }},
\label{eq:A:1.1}
\end{equation}

\begin{equation}
{\text{d}}{A_s} = \sqrt {h_x^2 + h_y^2 + 1} {\text{d}}x{\text{d}}y,
\label{eq:A:1.2}
\end{equation}
where ${h_x} = \partial h/\partial x$ and ${h_y} = \partial h/\partial y$ are the local gradients. The streamwise pressure force $F_{x}$ acting on an elemental surface patch is therefore

\begin{equation}
{\text{d}}{F_x} =  - p{n_x}{\text{d}}{A_s} = p{h_x}{\text{d}}x{\text{d}}y,
\label{eq:A:1.3}
\end{equation}
where $p$ is the local surface pressure relative to a uniform reference pressure and $n_{x}$ is the streamwise component of $\boldsymbol{n}$.

Integrating this contribution over the rough surface gives the streamwise pressure (form) drag, which is assumed to dominate the total wall drag in the fully rough regime. Thus $h_{x}$ provides the geometric projection of the local pressure onto the streamwise direction when the force is expressed per unit planform area. The present model explicitly represents pressure drag on windward-facing facets:

\begin{equation}
{\left[ {{h_x}} \right]_ + } = \max \left( {{h_x},0} \right),
\label{eq:A:1.4}
\end{equation}
where $[a]_{+} = \max  (a, 0)$. This windward-only approximation is consistent with the previous study \citep{ZGFMKJQYU} and is further supported by \citet{ZCWG9IM7P}, who found that leeward pressure recovery had a negligible influence on $k_{s}$ prediction for the surfaces examined.

Neglecting viscous stress and leeward pressure contributions, the modelled streamwise force balance is expressed as

\begin{equation}
{F_x} = \rho u_\tau ^2A = \rho U_R^2\iint_A {{p_R}\left( {x,y} \right){{\left[ {{h_x}\left( {x,y} \right)} \right]}_ + }{\text{d}}x{\text{d}}y},
\label{eq:A:1.5}
\end{equation}
where $\rho$ is the fluid density and ${p_R} = p/\rho U_R^2$ is the dimensionless pressure coefficient. Dividing by $\rho U_R^ 2 A$ gives

\begin{equation}
U_R^ +  = \frac{{{U_R}}}{{{u_\tau }}} = \left\langle {{p_R}\left( {x,y} \right){{\left[ {{h_x}\left( {x,y} \right)} \right]}_ + }} \right\rangle _A^{ - 1/2}.
\label{eq:A:1.6}
\end{equation}

\subsection{Local pressure response function based on momentum change}\label{app:momentum}

As illustrated in figure~\ref{fig:3}, the incident velocity component normal to the local tangent surface is

\begin{equation}
\rmDelta {u_n} = {U_m}\sin \alpha,
\label{eq:A:2.12}
\end{equation}
where $U$ is the magnitude of the incident flow velocity and $U_{m} = U\cos \varphi{}$ denotes its component along the horizontal direction of the steepest ascent.

Consider a local control volume enclosing the region over which this incident flow is redirected by the roughness element. Let $S$ denote the effective cross-sectional area of the interacting streamtube. The mass flux through this region scales as

\begin{equation}
\dot m = \rho {U_m}S.
\label{eq:A:2.13}
\end{equation}

Combined with equation \eqref{eq:A:2.12}, the corresponding surface-normal momentum-change rate is

\begin{equation}
\dot m\rmDelta {u_n} = \rho U_m^2S\sin \alpha.
\label{eq:A:2.14}
\end{equation}

In the fully rough regime, the dominant surface contribution to this momentum transfer is associated with surface pressure. Representing the required momentum change by an effective pressure force $F_{p,n}$ acting over an exposed surface area $S_{w}$, i.e. $F_{p,n} = p_{w}S_{w}$, gives

\begin{equation}
{p_w} = \rho U_m^2\frac{S}{{{S_w}}}\sin \alpha.
\label{eq:A:2.15}
\end{equation}

Introducing $C_{I}$ as a coefficient accounting for the area ratio $S/S_{w}$ and unresolved details of the local interaction region, and using the velocity projection $U_m=U\cos\varphi$ defined above, yields

\begin{equation}
\frac{{{p_w}}}{{\rho {U^2}}} = {C_I}\sin \alpha {\cos ^2}\varphi.
\label{eq:A:2.16}
\end{equation}

Because the absolute magnitude of the pressure response is subsequently represented by the global coefficient $C_{M}$, and only windward-facing contributions are explicitly retained, the pointwise orientation-dependent local pressure response function is written as

\begin{equation}
{p_{\mathrm{ref},0}} = \sin \alpha {\left( {{{[\cos \varphi ]}_ + }} \right)^2}.
\label{eq:A:2.17}
\end{equation}

\subsection{Numerical implementation of the DRM on gridded surfaces}
\label{app:drm-discretisation}

The surface elevation is supplied on a uniform rectangular grid with the rows aligned with the flow. Let $h_{i,j}=h(x_i,y_j)$, where $i$ increases downstream and $j$ in the spanwise direction. The grid spacings $\rmDelta x$ and $\rmDelta y$ may differ. For the height field $h$ and its filtered counterpart $h_L$, the streamwise and spanwise slopes are evaluated with centred second-order finite differences:
\begin{equation}
 h_x(x_i,y_j)=\frac{h_{i+1,j}-h_{i-1,j}}{2\rmDelta x},
 \qquad
 h_y(x_i,y_j)=\frac{h_{i,j+1}-h_{i,j-1}}{2\rmDelta y}.
 \label{eq:drm-grid-slopes}
\end{equation}
Indices are taken modulo the number of grid points in the corresponding direction. Thus the last column supplies the upstream neighbour of the first column, and the first and last rows are adjacent. For a finite measured patch, this convention amounts to periodically repeating the available topography. A height mismatch between opposite edges therefore enters the slopes evaluated across the join.

For the upstream search in equation~(\ref{eq:2.6}), we use the periodic construction of \citet{ZCWG9IM7P}. At each fixed $y_j$, two copies of the unfiltered streamwise height profile are placed end to end. The backward horizon is evaluated along the resulting $2n_x$ points, where $n_x$ is the number of columns in the original map. Only the downstream copy is retained. An element near the downstream end of the map can therefore shelter a point near its upstream end.

The streamwise and spanwise correlations $\rho_h(r_x,0)$ and $\rho_h(0,r_y)$ in equation~\eqref{eq:2.18} are evaluated by shifting the mean-subtracted height field $\tilde h$ periodically in each direction. To obtain $L_x^h$ and $L_y^h$ from~\eqref{eq:2.19}, the first crossing of $\mathrm{e}^{-1}$ is located by linear interpolation between the two sampled lags that bracket it. The periodic convolution in~\eqref{eq:2.20} uses the separable Gaussian weights of~\eqref{eq:2.21}, normalised to unit sum in each direction. For a transverse rib (class D) with identical streamwise profiles at every spanwise location, $\rho_h(0,r_y)=1$ for all spanwise lags $r_y$. The correlation therefore never reaches $\mathrm{e}^{-1}$, and the criterion in equation~\eqref{eq:2.19} yields no finite $L_y^h$. Since a normalised spanwise convolution leaves each profile unchanged, $h_L$ is obtained by applying the streamwise Gaussian filter of width $L_x^h$ to a single row. This reduction is used only when all rows of the height map are identical.

Additionally, for each surface, the elevation range from $\min(h)$ to $\max(h)$ is divided into 160 equal-width bins to compute the wall-normal distributions of surface height and modelled drag, with each grid cell weighted by its plan area for $f_h(z)$ and by its drag contribution for $D_M(z)$.

\subsection{Sensitivity to the finite-difference stencil and resolution at vertical faces}
\label{app:stencil-resolution}

Because vertical faces are not directly represented by height samples, their contributions are distributed among grid points near the foot and crest through the finite-difference approximation. Both the stencil and grid resolution may therefore affect the resulting drag distribution and roughness prediction. We assess these effects using the staggered cube array of \citet{ZCPVF5XSN} at $\lambda_p=0.25$ and the transverse square ribs of \citet{ZPF588BG2} (case 2D6k). Both geometries are sampled at $H/\rmDelta x=32$, 64 and 128, with the faces aligned with grid boundaries, where $H$ is the element height. Using the full-data-fitted DRM, table~\ref{tab:drm-grid} compares the three-point centred difference (3C) in \eqref{eq:drm-grid-slopes} with two five-point alternatives. The fourth-order stencil (5F) gives
\begin{equation}
\begin{aligned}
 h_x(x_i,y_j)&=
 \frac{8(h_{i+1,j}-h_{i-1,j})-(h_{i+2,j}-h_{i-2,j})}{12\rmDelta x},\\
 h_y(x_i,y_j)&=
 \frac{8(h_{i,j+1}-h_{i,j-1})-(h_{i,j+2}-h_{i,j-2})}{12\rmDelta y}.
\end{aligned}
\end{equation}
The weighted second-order stencil (5W) gives
\begin{equation}
\begin{aligned}
 h_x(x_i,y_j)&=
 \frac{2(h_{i+1,j}-h_{i-1,j})+(h_{i+2,j}-h_{i-2,j})}{8\rmDelta x},\\
 h_y(x_i,y_j)&=
 \frac{2(h_{i,j+1}-h_{i,j-1})+(h_{i,j+2}-h_{i,j-2})}{8\rmDelta y}.
\end{aligned}
\end{equation}
Each stencil is applied to both $h$ and $h_L$, and the autocorrelation lengths, Gaussian filter and upstream horizon are the same for all three stencils on a given grid.

Across a windward step, the dimensionless slopes $h_x\rmDelta x/H$ at the four successive points nearest the face are $(0,1/2,1/2,0)$ for the three-point stencil (3C), $(-1,7,7,-1)/12$ for 5F and $(1,3,3,1)/8$ for 5W. All three sequences sum to unity. Equation \eqref{eq:2.24}, however, retains only the positive streamwise slope $[h_x]_+$. The sum of positive contributions $\sum_i [h_x(x_i,y_j)]_+\,\rmDelta x$ therefore integrates to $H$ for 3C and 5W and to $7H/6$ for 5F.

\renewcommand{\thetable}{A\arabic{table}}
\setcounter{table}{0}
\begin{table}
\centering
\small
\setlength{\tabcolsep}{4pt}
\begin{tabular}{lrlrrrr}
\toprule
Surface & $H/\rmDelta x$ & Stencil & Crest (\%) & $d_M/H$ & $k_M/H$ & $k_s/H$\\
\midrule
Cubes & 32 & 3C & 67.59 & 0.675 & 0.322 & 2.166\\
 &  & 5F & 67.58 & 0.675 & 0.322 & 2.213\\
 &  & 5W & 67.29 & 0.672 & 0.325 & 2.182\\
 & 64 & 3C & 67.87 & 0.678 & 0.319 & 2.150\\
 &  & 5F & 67.86 & 0.678 & 0.319 & 2.195\\
 &  & 5W & 67.72 & 0.676 & 0.321 & 2.158\\
 & 128 & 3C & 68.00 & 0.679 & 0.318 & 2.142\\
 &  & 5F & 68.00 & 0.679 & 0.318 & 2.187\\
 &  & 5W & 67.93 & 0.678 & 0.319 & 2.146\\
\midrule
Ribs & 32 & 3C & 60.00 & 0.599 & 0.397 & 2.649\\
 &  & 5F & 60.00 & 0.599 & 0.397 & 2.707\\
 &  & 5W & 59.93 & 0.599 & 0.398 & 2.652\\
 & 64 & 3C & 60.10 & 0.600 & 0.397 & 2.644\\
 &  & 5F & 60.10 & 0.600 & 0.397 & 2.701\\
 &  & 5W & 60.06 & 0.600 & 0.397 & 2.645\\
 & 128 & 3C & 60.15 & 0.601 & 0.396 & 2.641\\
 &  & 5F & 60.15 & 0.601 & 0.396 & 2.698\\
 &  & 5W & 60.13 & 0.601 & 0.396 & 2.642\\
\bottomrule
\end{tabular}
\caption{Sensitivity to the finite-difference stencil and resolution. Crest denotes the fraction of integrated drag at the element crest; the remainder acts at the foot.}
\label{tab:drm-grid}
\end{table}

Grid refinement produces consistent but modest changes across all three stencils. From $H/\rmDelta x=32$ to 128, the crest drag fraction increases by 0.41--0.64 percentage points for the cubes and 0.14--0.20 percentage points for the ribs. Correspondingly, $d_M/H$ increases while $k_M/H$ decreases, with changes of 0.004--0.006 and 0.004--0.006, respectively, for the cubes, and 0.002 and 0.001--0.002 for the ribs. The resulting $k_s/H$ decreases by 1.11--1.65\% for the cubes and 0.30--0.38\% for the ribs. Most of these changes occur between the two coarser grids: refining from $H/\rmDelta x=64$ to 128 changes $k_s/H$ by no more than 0.56\% for the cubes and 0.12\% for the ribs.

The stencil effect is distinct from the resolution dependence. On the finest grid, 5F increases the integrated drag $M$ in \eqref{eq:2.25} by approximately 16.7\% for both surfaces relative to 3C, consistent with its excess positive projected-slope integral. Nevertheless, the crest drag fraction changes by less than 0.003 percentage points, while $d_M/H$ and $k_M/H$ remain unchanged to the reported precision. The corresponding increase in $k_s/H$ is only 2.10\% for the cubes and 2.17\% for the ribs. In contrast, 5W preserves the positive-slope integral while distributing it over four grid points rather than two. Although the two additional points carry approximately a quarter of the integrated drag on the finest grid, the crest drag fraction changes by only 0.072 and 0.019 percentage points for the cubes and ribs, respectively. The difference in $k_s/H$ between 5W and 3C also diminishes with refinement, reaching only 0.19\% for the cubes and 0.04\% for the ribs on the finest grid.

Overall, the DRM predictions exhibit limited sensitivity to the grid refinement and finite-difference stencil at vertical faces.

\section{Performance metrics and DRM calibration coefficients}
\subsection{Definitions of performance metrics}
\label{app:performance-metrics}

\begin{equation}
\mathrm{MRE}=\frac{1}{W}\sum_{i=1}^{N}w_i\left|\frac{\hat K_i-K_i}{K_i}\right|,
\label{eq:metric-mre}
\end{equation}
\begin{equation}
\mathrm{RMSE}=\left[\frac{1}{W}\sum_{i=1}^{N}w_i(\hat K_i-K_i)^2\right]^{1/2},
\label{eq:metric-rmse}
\end{equation}
\begin{equation}
R^2=1-\frac{\displaystyle\sum_{i=1}^{N}w_i(\hat K_i-K_i)^2}{\displaystyle\sum_{i=1}^{N}w_i(K_i-\bar K_w)^2},
\label{eq:metric-r2}
\end{equation}
\begin{equation}
\mathrm{RMSLE}=\left[\frac{1}{W}\sum_{i=1}^{N}w_i\ln^2\left(\frac{\hat K_i}{K_i}\right)\right]^{1/2},
\label{eq:metric-rmsle}
\end{equation}
where $W=\sum_{i=1}^{N}w_i$ and $\bar K_w=W^{-1}\sum_{i=1}^{N}w_iK_i$.

\subsection{DRM coefficients for each leave-one-class-out fold}

\makeatletter\let\CfourSavedTablePlacement\fps@table\def\fps@table{!htbp}\makeatother
\renewcommand{\thetable}{B\arabic{table}}
\setcounter{table}{0}
\begin{table}
\centering
\scriptsize
\setlength{\tabcolsep}{1pt}
\renewcommand{\arraystretch}{1.12}
\begin{tabular*}{\linewidth}{@{\extracolsep{\fill}}>{\centering\arraybackslash}m{0.40\linewidth}*{3}{>{\centering\arraybackslash}m{0.17\linewidth}}@{}}
\toprule
Held-out class & $N_{\mathrm{fit}}$ & $C_M$ & $a_R$ \\
\midrule
A. Cubes and cuboids         & 233 & 19.44 & 0.30 \\
B. Tapered elements          & 205 & 15.94 & 0.32 \\
C. Cylinders and ellipsoids  & 241 & 18.43 & 0.30 \\
D. Transverse ribs           & 231 & 24.30 & 0.27 \\
E. Periodic waves            & 248 & 19.36 & 0.30 \\
F. Synthetic random surfaces & 150 & 10.43 & 0.36 \\
G. Real-origin surfaces      & 252 & 18.96 & 0.30 \\
\addlinespace
None (full-data fit)         & 260 & 18.26 & 0.30 \\
\bottomrule
\end{tabular*}
\caption{DRM coefficients for the seven leave-one-class-out folds. In each fold, the coefficients were fitted to the $N_{\mathrm{fit}}$ surfaces in the six training classes. The final row gives the fit to all 260 surfaces.}
\label{tab:drm-loco-coefficients}
\end{table}

\FloatBarrier
\section{Supplementary details and results of model comparisons}\label{app:comparison}

\subsection{Recalibration and retraining of the benchmark models}
\label{app:benchmark-recalibration}

Recalibration retains the functional forms of both correlations and updates the empirical coefficients specified below. The recalibrated \citet{Z7HEXBP9M} correlation is

\begin{equation}
{k_s} = {k_{{\text{rms}}}}\left\{ {\begin{array}{*{20}{c}}   {{A_ + }{{\left[ {1 + \min \left( {1.5,{S_k}} \right)} \right]}^{{p_ + }}}} \\    {2.11} \\    {{A_ - }{{\left[ {2 + \max \left( { - 0.7,{S_k}} \right)} \right]}^{{p_ - }}}}  \end{array}{\text{    }}\begin{array}{*{20}{c}}   {{S_k} > 0} \\    {{S_k} = 0} \\    {{S_k} < 0}  \end{array}} \right..
\label{eq:B:A1}
\end{equation}

Four coefficients are recalibrated: $A_{+}, A_{-}, p_{+}$, and $p_{-}$.

The recalibrated \citet{ZZPCZZWWI} correlation is

\begin{equation}
{k_s} = {k_t}\left[ {1 - \exp \left( { - b\,E{S_x}} \right)} \right]\left( {{C_2}S_k^2 + {C_1}{S_k} + {C_0}} \right).
\label{eq:B:A2}
\end{equation}

Four coefficients are recalibrated: $b, C_{0}, C_{1}$, and $C_{2}$.

The wind-shade model was recalibrated, following the original formulation~\citep{ZCWG9IM7P}, by fitting the turbulence-spreading angle $\theta$ and the reference-height coefficient $a_L$ in $L_R=a_L k_p$. The two empirical correlations and the wind-shade model were calibrated by minimising the same mean squared logarithmic error \eqref{eq:3.1} as the DRM.

In each LOCO fold, the ENN was retrained following the procedure of~\citet{ZZLZXKXR5}, using surfaces from the six retained classes. The 63 input features comprised $k_t/k_{99}$ ($k_{99}$ is the difference between the 99.5th and 0.5th percentiles of surface elevation, estimated using a histogram with 100 equal-width bins), the minimum and maximum wavelengths normalised by $k_t/1.2$, 30 height-PDF bins, and 30 log-transformed spectral values. Each of the 50 independently initialised networks comprised three fully connected hidden layers with 64, 128, and 32 ReLU units, followed by a linear output layer. For each network, 10\% of the eligible training surfaces were randomly reserved for validation. The networks were trained using Adam to minimise the mean squared error in $k_s/k_{99}$, with an $L_2$ penalty of 0.003 on the hidden-layer weights and a batch size of 32. Training was performed for a fixed 2500 epochs, with learning rates of $10^{-3}$, $5\times10^{-4}$, and $10^{-4}$ over the first, second, and final 1000, 1000, and 500 epochs, respectively. The ensemble prediction for each held-out surface was calculated as the mean of the 50 final-epoch predictions.

\subsection{Cross-morphology performance of benchmark models}
\label{app:benchmark-performance}

\renewcommand{\thefigure}{C\arabic{figure}}\setcounter{figure}{0}
\begin{figure}[htbp]
\centering
\includegraphics[width=\linewidth,height=0.70\textheight,keepaspectratio]{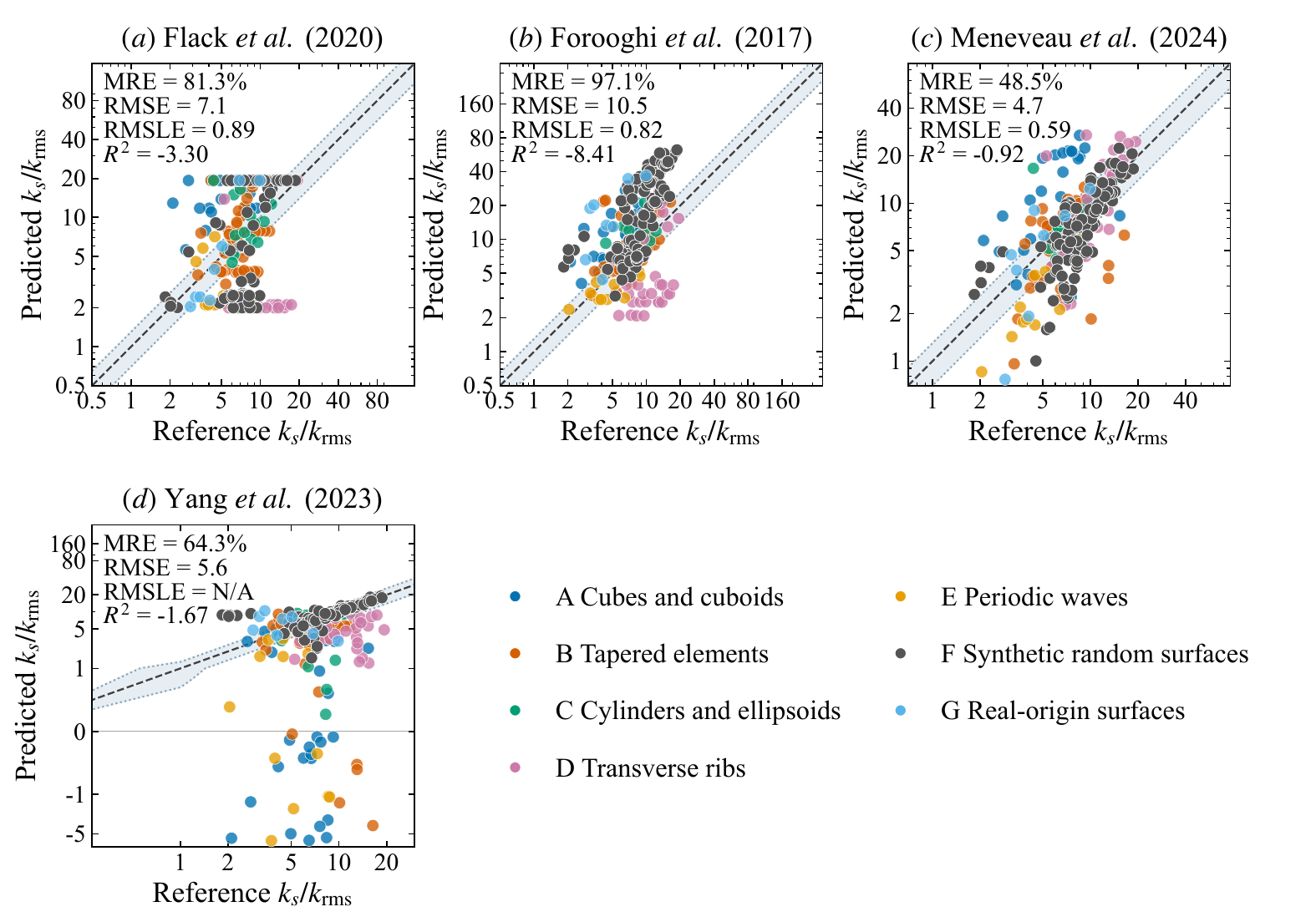}
\caption{Full-data predictions of the existing models using their published configurations: $(a)$ \citet{Z7HEXBP9M}, $(b)$ \citet{ZZPCZZWWI}, $(c)$ \citet{ZCWG9IM7P}, and $(d)$ \citet{ZZLZXKXR5}. The negative ENN predictions necessitate symmetric logarithmic (symlog) scales (linear threshold = 1) on both axes in panel (\textit{d}) and render RMSLE undefined; panels (\textit{a}--\textit{c}) use logarithmic scales. The dashed line denotes equality and shading denotes $\pm 30$\% relative error.}\label{fig:7}
\end{figure}

\begin{figure}[htbp]
\centering
\includegraphics[width=\linewidth,height=0.70\textheight,keepaspectratio]{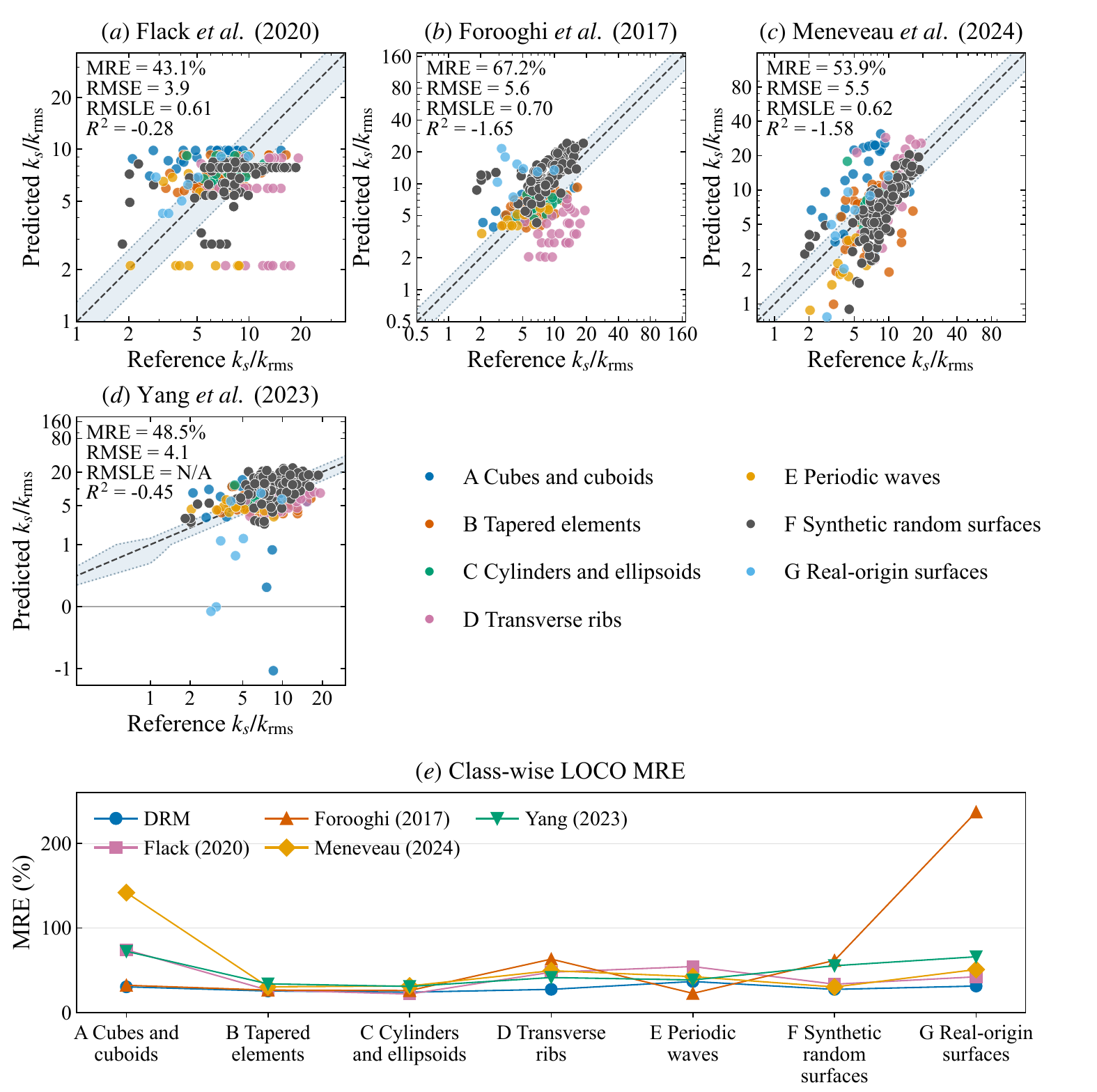}
\caption{LOCO predictions of $(a)$ \citet{Z7HEXBP9M}, $(b)$ \citet{ZZPCZZWWI}, $(c)$ \citet{ZCWG9IM7P}, and $(d)$ \citet{ZZLZXKXR5}. The negative ENN predictions necessitate symmetric logarithmic (symlog) scales (linear threshold = 1) on both axes in panel (\textit{d}) and render RMSLE undefined; panels (\textit{a}--\textit{c}) use logarithmic scales. The dashed line denotes equality and shading denotes $\pm 30$\% relative error. $(e)$ Class-wise LOCO MRE for DRM and the four existing models.}\label{fig:8}
\end{figure}

\FloatBarrier
\subsection{Class-balanced bootstrap statistics for full-data fit and LOCO}\label{app:bootstrap-statistics}

\makeatletter\let\CfourSavedTablePlacement\fps@table\def\fps@table{!htbp}\makeatother
\renewcommand{\thetable}{C\arabic{table}}
\setcounter{table}{0}
\begin{table}
\centering
\small
\setlength{\tabcolsep}{5pt}
\renewcommand{\arraystretch}{1.12}
\begin{tabular}{@{}l rrrr@{}}
\toprule
Model & MRE (\%) & RMSE & RMSLE & $R^{2}$ \\
\midrule
DRM (present)
  & $27.6 \pm 1.9$ & $2.5 \pm 0.2$
  & $0.32 \pm 0.02$ & $0.48 \pm 0.06$ \\
  & $[24.0,\,31.5]$ & $[2.1,\,2.8]$
  & $[0.29,\,0.35]$ & $[0.36,\,0.58]$ \\
\addlinespace[4pt]

\citet{Z7HEXBP9M}
  & $81.3 \pm 5.7$ & $7.1 \pm 0.3$
  & $0.89 \pm 0.03$ & $-3.37 \pm 0.61$ \\
  & $[70.9,\,93.1]$ & $[6.5,\,7.7]$
  & $[0.82,\,0.95]$ & $[-4.68,\,-2.29]$ \\
\addlinespace[4pt]

\citet{ZZPCZZWWI}
  & $97.1 \pm 9.4$ & $10.5 \pm 0.8$
  & $0.82 \pm 0.04$ & $-8.57 \pm 1.77$ \\
  & $[78.5,\,115.8]$ & $[8.9,\,12.0]$
  & $[0.74,\,0.90]$ & $[-12.36,\,-5.50]$ \\
\addlinespace[4pt]

Wind-shade \citep{ZCWG9IM7P}
  & $48.5 \pm 3.7$ & $4.7 \pm 0.4$
  & $0.59 \pm 0.03$ & $-0.95 \pm 0.37$ \\
  & $[41.6,\,56.2]$ & $[4.0,\,5.4]$
  & $[0.53,\,0.66]$ & $[-1.73,\,-0.32]$ \\
\addlinespace[4pt]

ENN \citep{ZZLZXKXR5}
  & $64.3 \pm 4.9$ & $5.6 \pm 0.3$
  & N/A & $-1.71 \pm 0.33$ \\
  & $[55.2,\,74.2]$ & $[5.0,\,6.1]$
  & & $[-2.40,\,-1.13]$ \\
\bottomrule
\end{tabular}
\caption{Class-balanced bootstrap statistics for full-data fit. For each model, the first line reports the bootstrap mean $\pm$ standard deviation and the second line gives the percentile 95\% CI. Statistics are obtained from $10^4$ paired, class-stratified resamples with replacement, preserving the number of cases in each of the seven classes. DRM uses the full-data fit, and the literature models use their published configurations. RMSLE is undefined for ENN because some predictions are negative.}
\label{tab:bootstrap_full-data}
\end{table}

\begin{table}
\centering
\small
\setlength{\tabcolsep}{5pt}
\renewcommand{\arraystretch}{1.12}
\begin{tabular}{@{}l rrrr@{}}
\toprule
Model & MRE (\%) & RMSE & RMSLE & $R^{2}$ \\
\midrule
DRM (present)
  & $29.1 \pm 1.9$ & $2.6 \pm 0.2$
  & $0.34 \pm 0.02$ & $0.40 \pm 0.06$ \\
  & $[25.4,\,33.0]$ & $[2.3,\,3.0]$
  & $[0.31,\,0.37]$ & $[0.27,\,0.51]$ \\
\addlinespace[4pt]

\citet{Z7HEXBP9M}
  & $43.1 \pm 3.3$ & $3.9 \pm 0.2$
  & $0.61 \pm 0.04$ & $-0.29 \pm 0.13$ \\
  & $[36.8,\,49.8]$ & $[3.4,\,4.3]$
  & $[0.53,\,0.69]$ & $[-0.57,\,-0.05]$ \\
\addlinespace[4pt]

\citet{ZZPCZZWWI}
  & $67.1 \pm 9.0$ & $5.5 \pm 0.5$
  & $0.70 \pm 0.05$ & $-1.67 \pm 0.47$ \\
  & $[50.8,\,85.6]$ & $[4.6,\,6.5]$
  & $[0.61,\,0.79]$ & $[-2.69,\,-0.87]$ \\
\addlinespace[4pt]

Wind-shade \citep{ZCWG9IM7P}
  & $54.0 \pm 4.3$ & $5.5 \pm 0.4$
  & $0.62 \pm 0.03$ & $-1.62 \pm 0.51$ \\
  & $[46.0,\,62.6]$ & $[4.6,\,6.3]$
  & $[0.55,\,0.68]$ & $[-2.72,\,-0.73]$ \\
\addlinespace[4pt]

ENN \citep{ZZLZXKXR5}
  & $48.5 \pm 3.2$ & $4.1 \pm 0.2$
  & N/A & $-0.46 \pm 0.15$ \\
  & $[42.4,\,54.7]$ & $[3.8,\,4.5]$
  & & $[-0.78,\,-0.20]$ \\
\bottomrule
\end{tabular}
\caption{Class-balanced bootstrap statistics for LOCO. For each model, the first line reports the
bootstrap mean $\pm$ standard deviation and the second line gives the percentile 95\% CI. Statistics are obtained from $10^4$ paired, class-stratified resamples with replacement, preserving
the number of cases in each of the seven classes. RMSLE is undefined for ENN because some predictions are negative.}
\label{tab:bootstrap_loco}
\end{table}

\FloatBarrier
\subsection{Class-wise distributions of geometric-height-based reference height}

\begin{figure}[htbp]
\centering
\includegraphics[width=\linewidth,height=0.70\textheight,keepaspectratio]{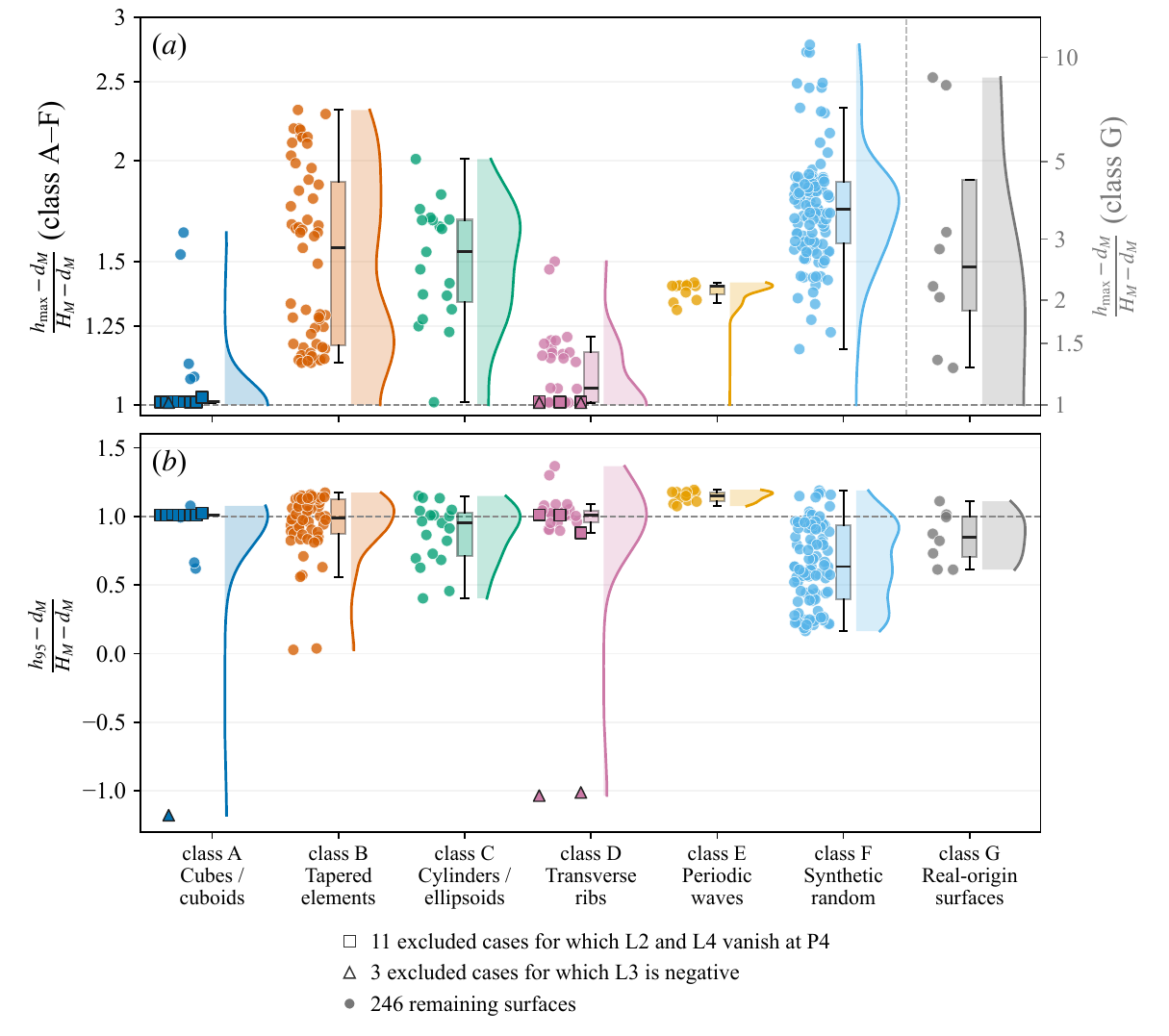}
\caption{Class-wise distributions of the normalised geometric-height-based reference height with P5 as the pressure closure: $(a)$ $(h_{\mathrm{max}}-d_{M})/(H_{M}-d_{M})$ and $(b)$ $(h_{\mathrm{95}}-d_{M})/(H_{M}-d_{M})$, shown using individual observations, box plots and half-violin densities. Here, $H_M$ is the 95\% cumulative-drag height ($\eta=0.95$), not to be confused with the 95th-percentile surface height $h_{95}$. In panel $(a)$, classes A--F use the left ordinate, whereas class G uses the separate right ordinate.}\label{fig:C3}
\end{figure}

\FloatBarrier
\subsection{LOCO accuracy under different pressure closures assessed by paired bootstrap}
\label{app:pressure_closure_bootstrap}

\begin{table}
\centering
\footnotesize
\setlength{\tabcolsep}{5pt}
\renewcommand{\arraystretch}{1.12}
\begin{tabular}{@{}lccc@{}}
\toprule
 & \multicolumn{2}{c}{Reduction in LOCO MRE (percentage points)}
 & Positive reductions \\
\cmidrule(lr){2-3}
Comparison & Mean $\pm$ SD & 95\% CI & (\% of replicates) \\
\midrule
$\mathrm{P0}\to\mathrm{P1}$ & $\phantom{0}1.8 \pm 1.2$ & $[-0.7,\,4.3]$ & $\phantom{0}92.11$ \\
$\mathrm{P1}\to\mathrm{P2}$ & $\phantom{0}0.3 \pm 0.5$ & $[-0.5,\,1.3]$ & $\phantom{0}80.14$ \\
$\mathrm{P2}\to\mathrm{P3}$ & $\phantom{0}7.3 \pm 1.9$ & $[3.6,\,11.2]$ & $100.00$ \\
$\mathrm{P3}\to\mathrm{P4}$ & $\phantom{0}1.7 \pm 2.5$ & $[-3.1,\,6.8]$ & $\phantom{0}74.41$ \\
$\mathrm{P4}\to\mathrm{P5}$ & $\phantom{0}1.8 \pm 1.8$ & $[-1.8,\,5.3]$ & $\phantom{0}83.40$ \\
\midrule
$\mathrm{P0}\to\mathrm{P5}$ (overall)
 & $12.9 \pm 2.2$ & $[8.9,\,17.5]$ & $100.00$ \\
\bottomrule
\end{tabular}
\caption{Paired bootstrap estimates ($10^4$ class-stratified resamples with replacement) of the reduction in LOCO MRE for the L4 length closure. For each comparison, a positive reduction indicates a lower MRE for the later pressure configuration. SD means the standard deviation.}
\label{tab:L4_paired_bootstrap}
\end{table}

\FloatBarrier
\section{Streamwise profiles of local pressure drag}\label{app:profiles}

\renewcommand{\thefigure}{D\arabic{figure}}\setcounter{figure}{0}
\begin{figure}[htbp]
\centering
\includegraphics[width=\linewidth,height=0.70\textheight,keepaspectratio]{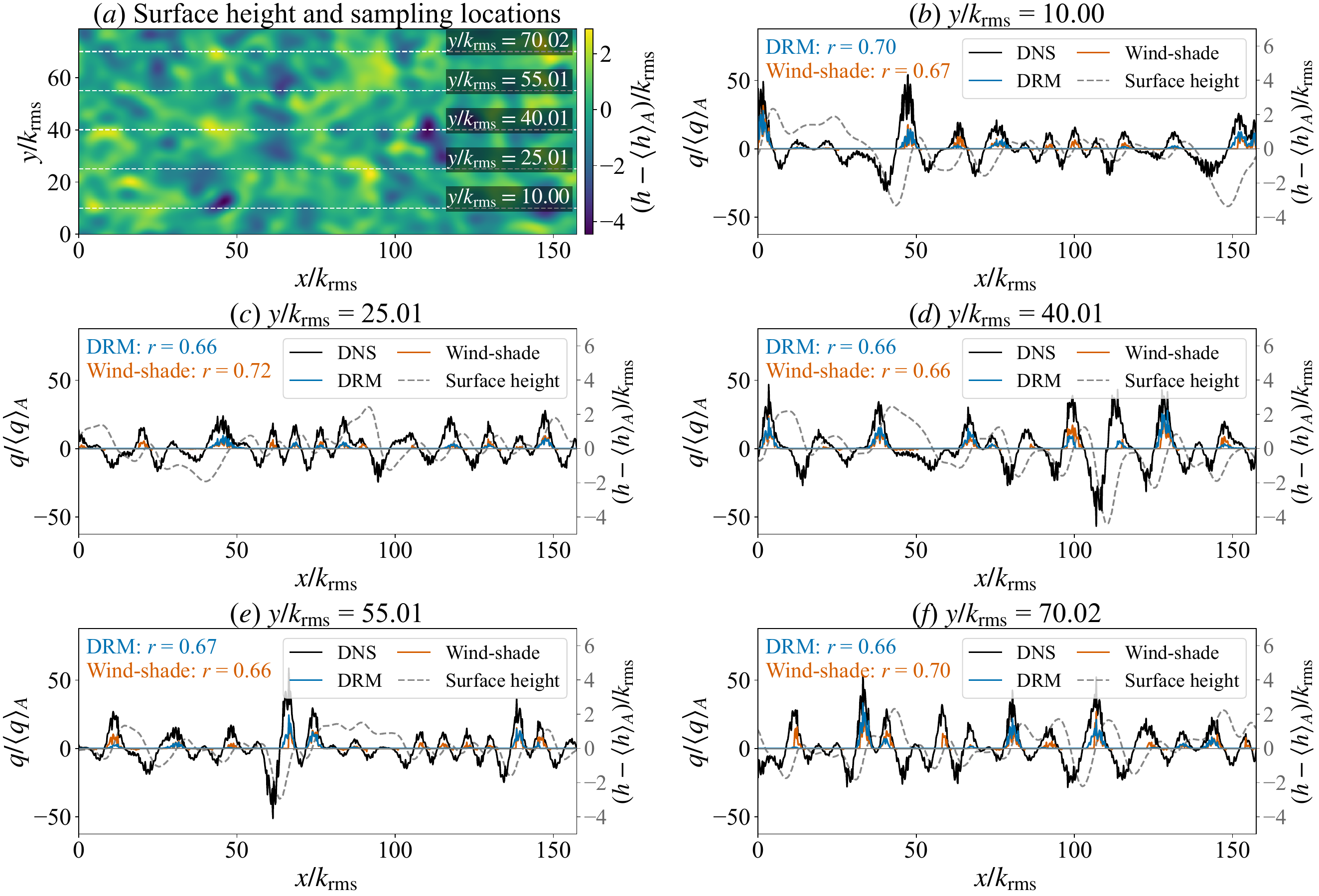}
\caption{Streamwise variations in local pressure drag predicted by DRM and wind-shade compared with DNS for the grit-blasted roughness surface of \citet{ZM6EFQEKA} at $Re_{\tau}=540$. $(a)$ Normalised surface elevation, with dashed lines indicating the five sampling locations. (\textit{b}--\textit{f}) Streamwise profiles of normalised pressure drag $q/\langle q\rangle_A$ at $y/k_{\mathrm{rms}}=10$, 25, 40, 55 and 70, respectively. Grey dashed curves show the corresponding mean-subtracted surface elevation $(h-\langle h\rangle_A)/k_{\mathrm{rms}}$, referenced to the right axis.}\label{fig:D1}
\end{figure}

Figure~\ref{fig:D1} compares the streamwise pressure-drag profiles at five spanwise locations to further assess the spatial consistency of the model predictions. The Pearson correlation coefficients range from $r=0.66$ to 0.70 for DRM and from $r=0.66$ to 0.72 for wind-shade, indicating relatively consistent predictive performance across the sampled locations, with neither model showing a systematic advantage. The profiles also reveal substantial local differences in drag magnitude despite the general correspondence in the positions of dominant positive-drag peaks, providing a more detailed view of the pointwise discrepancies identified in figure~\ref{fig:10}.

\FloatBarrier
\bibliographystyle{jfm}
\bibliography{references}
\end{document}